\documentclass{aa}
\usepackage{graphicx}
\usepackage{txfonts}
\usepackage{makecell}
\usepackage{subcaption}
\usepackage{lscape}
\usepackage{placeins}
\usepackage{booktabs} 
\usepackage{natbib}
\usepackage{siunitx}
\usepackage{amsmath}
\usepackage{xcolor}
\usepackage[colorlinks=true, linkcolor=blue, citecolor=blue, urlcolor=red]{hyperref}
\usepackage{longtable}
\usepackage{lastpage}

\makeatletter
\renewcommand*\aa@pageof{, page \thepage{} of \pageref*{LastPage}}
\makeatother
\begin{document}

\title{Searching for the origin of the runaway star HD~254577 in the supernova remnant IC~443}

\author{Sai Nathin Aruna Ravi\thanks{Corresponding author: sainathinar@gmail.com}$^{,}$\inst{1}, 
        Baha Din\c{c}el\inst{1},
        Ralph Neuh{\"a}user\inst{1},
        Markus Mugrauer\inst{1},\\
        Sinan~K. Yerli\inst{2},
        A\c{s}k{\i}n Ankay \inst{3},
        Kai-Uwe Michel\inst{1},
        G\"unay Payl\i{}\inst{1},
        Mariya Jory\inst{1},
        \and Sirja Dorn\inst{4}
        }

\institute{
Astrophysikalisches Institut und Universit\"ats-Sternwarte Jena, 07745 Jena, Germany
\and Orta Do\u{g}u Teknik \"Universitesi, Department of Physics, 06800 Ankara, Turkey
\and Bo\u{g}azi\c{c}i University, Department of Physics, 34342 \.{I}stanbul, Turkey
\and Landesschule Pforta, 06628 Naumburg, Germany}

\date{Received / Accepted}

\abstract
{Runaway stars originate through dynamical ejection from a dense cluster (Dynamical Ejection Scenario, DES) or binary disruption by a Supernova (Binary Supernova Scenario, BSS). HD~254577 is a massive runaway star (B0.5II) on the eastern rim of IC~443, proposed as the pre-supernova (SN) binary companion to the progenitor of the remnant and the neutron star (NS) CXOU~J061705.3+222127.}
{We systematically test both scenarios for HD~254577 to identify its ejection mechanism, constrain the explosion site of IC~443, and derive independent estimates of the progenitor and runaway star masses.}
{We performed Monte Carlo traceback simulations of HD~254577 against 60 Gaia-based open cluster candidates. We derived ages for kinematically plausible candidates via isochrone fitting on color-magnitude diagrams (CMDs) and spectroscopy of their members. We also performed separate tracebacks for the HD~254577--NS pair and for the NS relative to the geometric center of IC~443. We determined the age of the stellar group at the inferred explosion site through isochrone fitting on CMDs, and we derived a current mass estimate for HD~254577 from multi-band photometry.}
{Only the stellar open cluster OC~0310 is found to be eligible for a close encounter, yet its age of ${\sim}16$\,Myr and its short flight-time rule out a DES origin. The HD~254577--NS pair is consistent with BSS and flight-times of 10--30\,kyr match the age of IC~443, while the NS does not trace back to the geometric center. The stellar group at the explosion site has an age of 10--16\,Myr, suggesting a zero-age main-sequence progenitor mass of 13.6--19.3\,$\rm{M}_{\odot}$. The current mass of HD~254577 is found to be 6.0--14.4\,$\rm{M}_{\odot}$.}
{A DES origin for HD~254577 appears unlikely. The BSS tracebacks, the off-centered NS trajectory, and the stellar group age together strongly support a BSS origin in IC~443.}


\authorrunning{Sai Nathin Aruna Ravi et al.}
\maketitle

\section{Introduction}

Runaway stars are high velocity stars which are ejected from their birthplaces through two mechanisms, dynamical ejection via gravitational interactions in dense stellar clusters \citep{1967BOTT....4...86P}, or binary supernova (SN) disruption, where the SN of the initially more massive star usually unbinds the system \citep{1961BAN....15..265B}, or a sequential combination of both, the two-step ejection \citep{2010MNRAS.404.1564P}. If the compact object receives only a small kick and/or the secondary retains most of the mass through conservative mass transfer, the system can remain bound \citep{1993SSRv...66..309V}, as in the runaway high-mass X-ray binaries 4U1700$-$37 \citep{2001A&A...370..170A} and Vela X-1 \citep{1997ApJ...475L..37K}. Their peculiar velocities are typically larger than 25\,km\,s$^{-1}$ in 3D \citep{2011MNRAS.410..190T,Tetzlaff2013}, though higher thresholds of 30--40\,km\,s$^{-1}$ have also been suggested in the literature \citep{2001ApJ...555..364B,2001A&A...365...49H}. \citet{2000ApJ...544L.133H} provided an early observational case for both mechanisms, suggesting that the runaways AE~Aurigae, $\mu$~Columbae and $\iota$~Orionis originated from a binary-binary encounter in the Trapezium cluster about 2.5~Myr ago, and that $\zeta$~Oph and PSR~B1929$+$10 were ejected from Upper Scorpius approximately 1~Myr ago following a SN. The accuracy of these claims, however, was fundamentally limited by the astrometric precision available at the time and have been re-visited by \citet{2015A&A...577A.111K,2022A&A...663A..39B} and \citet{2020MNRAS.498..899N};
the latter found that $\zeta$~Oph and the progenitor of PSR~B1706$-$16 formed a pair in Upper Centaurus Lupus, which was confirmed by \citet{2026A&A...708A.222B} for the large and massive sub-group SigMA 15.

The relative contributions of the two ejection mechanisms to the population of runaway stars remain debated: \citet{2001A&A...365...49H} found from individual kinematic tracebacks that roughly two-thirds of OB runaways originate from the binary supernova scenario (BSS), while \citet{2011Sci...334.1380F} found from N-body simulations that dynamical ejection alone can reproduce the observed runaway fraction of $\sim$20\% among massive OB stars. Gaia-based studies have not settled the question: the higher runaway fractions and velocities of O-type compared to Be-type stars were taken to favor the dynamical ejection scenario (DES; \citealt{2023A&A...679A.109C}), whereas the rotation and binarity of Galactic O-type runaways suggest that the BSS dominates among fast rotators and the DES and the two-step scenario among the high-velocity ones \citep{2026A&A...705A.215C}. Since both mechanisms are viable in principle, a systematic test of the DES is necessary before the BSS can be accepted as the origin of any specific runaway star. \citet{2022A&A...663A..39B} further showed that the comparison of cluster age with the runaway flight time can serve as a criterion for distinguishing between the two ejection mechanisms. In particular, the DES is most efficient during the early phases of cluster evolution, with clusters older than 3~Myr having largely completed their phase of frequent dynamical ejections \citep{2016A&A...590A.107O}, making a BSS origin more probable for runaways associated with older clusters. This was demonstrated observationally by \citet{2024A&A...691A..63D}, who ruled out a dynamical ejection origin for an OB-runaway candidate in Berkeley~97 on the basis of the cluster age exceeding this 3~Myr threshold, demonstrating the importance of systematically testing the DES before the BSS can be established as the origin.

The kinematic approach for tracing the origins of individual runaway stars and NSs was introduced by \citet{2001A&A...365...49H}, who first applied Monte Carlo orbit traceback simulations for this purpose, and was subsequently extended to NS--runaway star pairs and associations by \citet{2009AstL...35..396B,2021AstL...47..224B}, \citet{2009MNRAS.400L..99T,2010MNRAS.402.2369T,2011MNRAS.417..617T,2012PASA...29...98T,2013MNRAS.435..879T,2014MNRAS.438.3587T} and \citet{2020MNRAS.498..899N}.

The identification of runaway stars inside supernova remnants (SNRs) as pre-SN binary companions provides direct constraints on explosion centers, progenitor masses, and SNR distances, and population synthesis predicts that Gaia DR3 alone could increase the number of known SN-ejected companions near young SNRs and NSs by a factor of about 5--10 \citep{2023MNRAS.522.2029C}. Several studies have proposed specific runaway stars as survivors of BSSs within SNRs, where a recent explosion is confirmed and the runaway is expected to remain nearby. A highly confident example is HD~37424, a B0.5V runaway inside SNR~S147, whose trajectory was shown to align with that of the pulsar PSR~J0538+2817 approximately 30~kyr ago \citep{2015MNRAS.448.3196D}. More recently, \citet{2026A&A...707A..50D} identified HD~254577, a B0.5II star on the eastern rim of SNR IC~443, as a strong candidate for the pre-SN binary companion to the remnant's progenitor and to the NS CXOU~J061705.3+222127. They showed that the peculiar proper motion of HD~254577 traces back to the same region as the NS, and that blue-shifted interstellar medium absorption lines in its spectrum place it inside the SNR, strongly favoring the BSS. A systematic test of the dynamical ejection alternative for HD~254577, however, has not yet been carried out.

In this work, under the alternative hypothesis that HD~254577 originated via the DES, we search for its parent open cluster using Gaia-based catalogs and Monte Carlo orbit traceback simulations, following the methods of \citet{2001A&A...365...49H}, \citet{2010MNRAS.402.2369T,2012PASA...29...98T} and \citet{2020MNRAS.498..899N}. For the clusters that yield a statistically notable close encounter we carry out an independent membership analysis, isochrone fitting in optical and near-infrared (NIR) color-magnitude diagrams (CMDs), and spectroscopy of its brightest members to determine cluster parameters. We additionally test the BSS by performing Monte Carlo tracebacks of the HD~254577 and the NS pair, and of the NS relative to the geometric center of IC~443. Finally, we search for a stellar group at the explosion site inferred from the traceback and determine its age through isochrone fitting on CMDs, providing an independent estimate of the age of HD~254577. 

\section{The IC~443 complex and associated objects}

Before presenting the kinematic analysis, we briefly review the relevant properties of the SNR IC~443, its associated NS CXOU~J061705.3$+$222127, and the runaway star HD~254577.

\subsection{SNR IC~443}

IC~443 (also known as G189.1$+$03.0) is a mixed-morphology SNR with an angular diameter of 45\,arcmin in the Galactic anticenter direction \citep{1998ApJ...503L.167R, 2025JApA...46...14G}. Its bright shell morphology is consistent across radio, X-ray, and optical bands \citep{1984ApJ...281..658F, 1994A&A...284..573A, 2004AJ....127.2277L}, with centrally peaked X-ray emission distinguished by peaks in the north and center, attributed to cloud evaporation \citep{1988ApJ...335..215P, 2008A&A...485..777T}. The remnant shows two semishells with differing radii and centroids, a consequence of expansion into an inhomogeneous environment \citep{1986A&A...164..193B}, and it interacts strongly with dense atomic and molecular clouds \citep{1997ApJ...489..143C, 2005ApJ...620..758S}. IC~443 also spatially overlaps with the older SNR~G189.6$+$03.3 \citep{1994A&A...284..573A, 2023A&A...680A..83C}. \citet{2026NatCo..17.6190M} state that both SNRs interact with the same molecular cloud complex. Based on this finding, they proposed that the progenitors of the two SNRs were originally members of a binary system. Shocked optical filaments exhibit velocities of $60$--$100$\,km\,s$^{-1}$ \citep{1969SvA....13..192L, 1980ApJ...242.1023F, 2024MNRAS.532.2570B}, while diffuse H$\alpha$ emission reaches up to 350\,km\,s$^{-1}$, implying a shock velocity $\sim$400\,km\,s$^{-1}$ \citep{1979A&A....71...29L}. The remnant is spatially and kinematically associated with the Gem\,OB1 association and the Sh\,2--249 H\,\textsc{ii} region at a distance of $\sim$1.5\,kpc \citep{1968AJ.....73..135G, 1978ApJS...38..309H}. Extinction toward the northeastern shell is found to be $A_V = 2$--$6$\,mag \citep{1984ApJ...281..658F, 2013ApJ...768L...8K}, with a sharp increase beyond 1.6\,kpc \citep{2024MNRAS.531.4212D}. Recent $\gamma$-ray observations have further established IC~443 as a site of efficient particle acceleration. The Large High Altitude Air Shower Observatory (LHAASO) detected a compact $\gamma$-ray source with a spectrum extending to sub-PeV energies, showing that the SNR shock accelerates cosmic rays to very high energies \citep{2025arXiv251026112C}. Observations with the High Altitude Water Cherenkov (HAWC) observatory similarly detect emission up to $\sim$30 TeV \citep{2025ApJ...992...22A}.

The exact age of IC~443 remains debated. Early estimates placed it as young as $\sim$3\,kyr \citep{1988ApJ...335..215P} or as old as $\sim$30\,kyr \citep{1999ApJ...511..798C}, while more recent analyses favor intermediate values of 4--10\,kyr \citep{2008A&A...485..777T} or 10--20\,kyr \citep{2005ApJ...631..935K}, broadly consistent with the cooling age of its associated NS (see Sect.\,\ref{sec:ns} below). The remnant originated from a core-collapse SN \citep{2008A&A...485..777T}. From the analysis of a jet-like structure in the northwest, \citet{2018A&A...615A.157G} proposed a massive progenitor of $\sim$30\,M$_\odot$. By studying the runaway star's neighboring stars and its possible host open cluster, \citet{2026A&A...707A..50D} independently derived a zero-age main sequence (ZAMS) mass of 31--64\,M$_\odot$ and a final mass of 16--21\,M$_\odot$ for the progenitor, considering mass loss for solar metallicity.

\citet{2026A&A...707A..50D} determined the distance of IC~443 precisely as $1701^{+55}_{-54}$~pc from the geometric distance of the runaway star HD~254577 from \citet{2021AJ....161..147B}. From archival optical spectra, they measured [\ion{S}{ii}]/H$\alpha$ $= 1.25 \pm 0.38$ across the main body of IC~443, higher than the surrounding northeastern region ($0.61 \pm 0.14$, consistent with H\,\textsc{ii} emission), with ratios reaching as high as 1.33 outside the bright filaments, suggesting the true extent of the SNR is larger than its apparent boundary. They also found [\ion{O}{iii}]/H$\beta$ $= 1.19 \pm 0.42$ in the northeastern region indicating a shock velocity of $\sim$72\,km\,s$^{-1}$ with a complete recombination zone, while the comparatively low [\ion{O}{iii}]/H$\beta$ ratios in the eastern and southern regions are consistent with significant shock deceleration due to interaction with the surrounding dense molecular clouds. This inhomogeneous environment is also reflected in the asymmetric morphology of IC~443, which can cause the geometric center of the remnant to be offset from the explosion site.

\begin{figure}
\centering
\includegraphics[width=0.49\textwidth, height=9.02cm]{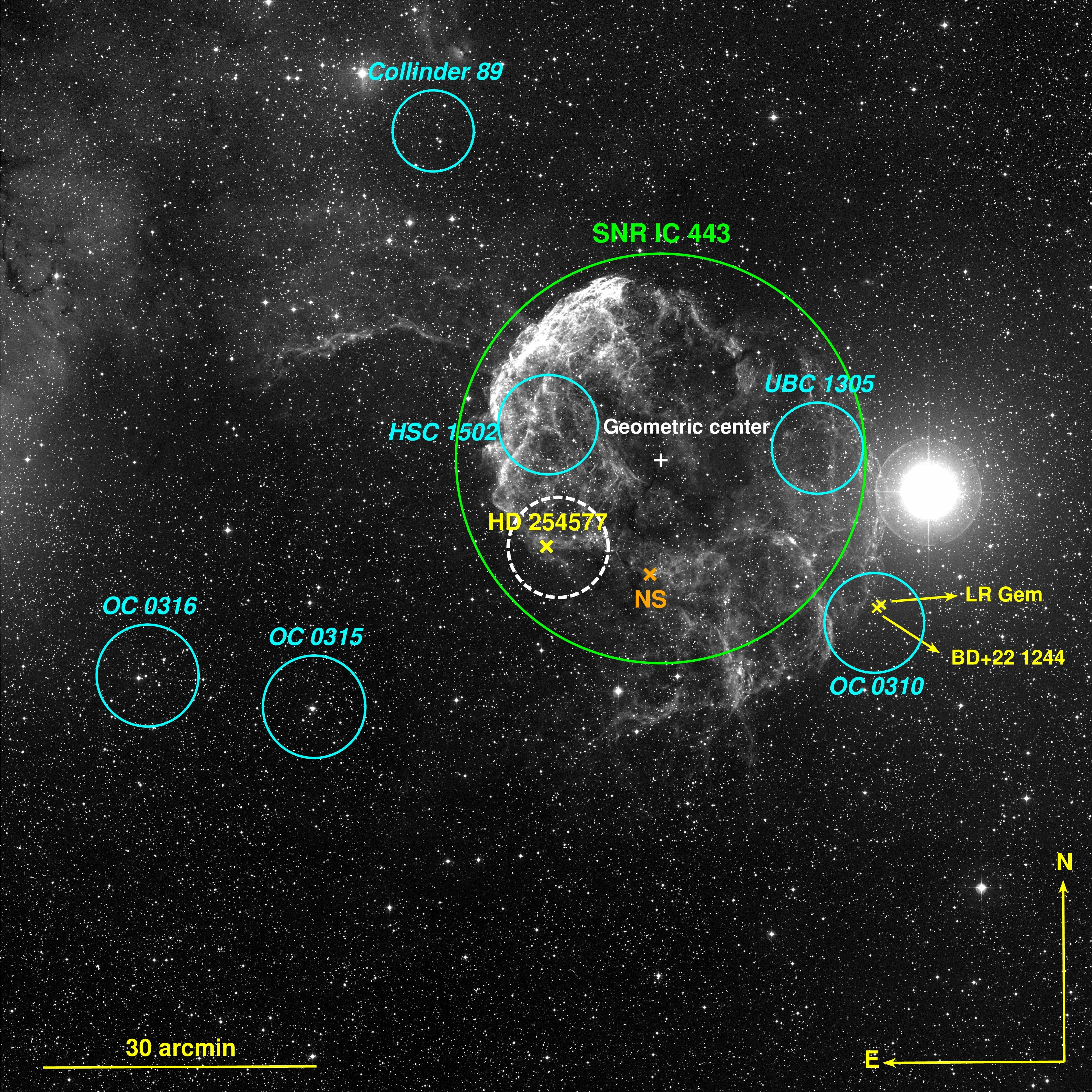}
\caption{Optical (STScI DSS2 red) $2^{\circ} \times 2^{\circ}$ image of the search region centered on HD~254577. The DES candidate open clusters are indicated by cyan circles and the SNR IC~443 by the large green circle. The white cross denotes the geometric center of SNR IC~443, the yellow and orange $\times$ symbols inside IC~443 mark the positions of the runaway star and the NS, respectively. The two yellow $\times$ symbols inside OC~0310 indicate the brightest members spectroscopically analyzed in this work. The white dashed circle represents the search area for the stellar group centered on the explosion site.}
\label{fig:IC443fullmarked}
\end{figure}

\subsection{CXOU~J061705.3+222127}
\label{sec:ns}
The compact object associated with IC~443 is the radio-quiet X-ray NS CXOU~J061705.3+222127, located $\sim$12 arcmin south of the geometric center of the SNR  and first detected in X-rays by \citet{1997ApJ...484..350K}. It exhibits both blackbody emission and a cometary pulsar wind nebula (PWN) in X-rays \citep{2001A&A...376..248B, 2001ApJ...554L.205O}. No pulsations have been detected, likely because the pulsar beam does not intersect our line of sight. Spectral modeling yields an effective temperature of approximately $6.8 \times 10^5$\,K for a hydrogen-atmosphere fit and $\sim$$1.6 \times 10^6$\,K for a blackbody fit, comparable to the Vela pulsar \citep{2015ApJ...808...84S}. Its cooling age is therefore consistent with the 10--30\,kyr range proposed for IC~443 \citep{2015ApJ...808...84S, 2006ARA&A..44...17G}. From the bolometric luminosity of the PWN, the NS has been inferred to have a spin period of $\sim$250\,ms, a dipole magnetic field strength of approximately $2.0 \times 10^{13}$\,G, and a possible spin-down luminosity of $(1$--$30) \times 10^{36}$\,erg\,s$^{-1}$ \citep{2015ApJ...808...84S}. An origin in the older SNR~G189.6$+$03.3 had been proposed by \citet{2004AJ....127.2277L}, but is disfavored because the very soft X-ray spectrum of that remnant implies an age of $\sim$100\,kyr, inconsistent with the NS cooling age \citep{2024MNRAS.532.2570B, 2026A&A...707A..50D}. We therefore follow \citet{2026A&A...707A..50D} in treating CXOU~J061705.3+222127 as the compact remnant of IC~443.

Crucially for the present work, the bow-shock morphology of the NS does not point back to the geometric center \citep{2001ApJ...554L.205O, 2026A&A...707A..50D}. The cometary tail of the PWN has a parallactic angle of $71^\circ \pm 5^\circ$, indicating motion predominantly from east to west rather than away from the geometric center \citep{2001ApJ...554L.205O, 2004AJ....127.2277L}. Its proper motion, though measured with large uncertainties, is $\mu_{\alpha}^{*} = -22.3 \pm 33.9$\,mas\,yr$^{-1}$ and $\mu_\delta = -0.1 \pm 33.9$\,mas\,yr$^{-1}$ \citep{2015ApJ...808...84S}, consistent with westward motion, while the transverse velocity is estimated at $\sim$230\,km\,s$^{-1}$ from the PWN morphology \citep{2006ApJ...648.1037G}. \citet{2026A&A...707A..50D} showed that tracing the motion of the runaway star HD\,254577 back in time points to a possible explosion site, offset from the geometric center of the remnant. This offset is consistent with the asymmetric shell morphology of IC~443 and underlies the kinematic analysis presented in Sect.~\ref{sec:bss}.

\subsection{HD~254577}

HD~254577 is a massive, B0.5II type, hot, evolved star situated on the eastern rim of the SNR. The star has an effective temperature of 24,000 $\pm$ 1,000 K and surface gravity $\log (g\,\rm{[cm\,s^{-2}]}) = 2.75 \pm 0.25$ \citep{2026A&A...707A..50D}. From Gaia DR3 \citep{2016A&A...595A...1G,2023A&A...674A...1G}, the parallax is $\varpi = 0.5513 \pm 0.0175$ mas with a RUWE value of 0.938, and it has a geometric distance of $r_{\rm geo} = 1701^{+55}_{-54}$ pc \citep{2021AJ....161..147B}, with proper motion values of $\mu_{\alpha}^{*} = 4.303 \pm 0.019$ mas yr$^{-1}$ and $\mu_{\delta} = -1.464 \pm 0.014$ mas yr$^{-1}$. The weighted mean heliocentric radial velocity (RV) is $\mathrm{RV}_{\rm helio} = 17.1 \pm 2.4$\,km\,s$^{-1}$ with a standard deviation of 3.9\,km\, s$^{-1}$, resulting in a 3D peculiar velocity of $31.3^{+1.0}_{-0.9}$\,km\,s$^{-1}$ \citep{2026A&A...707A..50D}. This exceeds the 25\,km\,s$^{-1}$ threshold of \citet{2011MNRAS.410..190T} and the conventional 30\,km\,s$^{-1}$ criterion commonly used to classify a star as a runaway \citep[e.g.,][]{1986ApJS...61..419G, 2001A&A...365...49H, 2011MNRAS.414.3501E}. Its age is estimated at 4-6 Myr (log (age[yr])= $6.7\pm0.1$), derived from isochrone fitting in the Kiel diagram, yielding a current mass of 26--41~M$_\odot$ and a ZAMS mass of 28--54~M$_\odot$ \citep{2026A&A...707A..50D}. They also identified a nearby sparse stellar group, including a more compact subgroup centered on the massive star HD~254477, as a plausible birth site for HD~254577 (see Sect.~\ref{sec:stellargroup}).

\section{Data compilation}

To test whether HD~254577 could have been dynamically ejected from a nearby young open cluster, we first compiled a comprehensive sample of open cluster candidates against which to run Monte Carlo orbit traceback simulations. We therefore selected three open cluster catalogs on the basis of their completeness and availability of kinematic data: \citet{2024A&A...686A..42H} and \citet{2021A&A...652A.102H}, both based on Gaia~DR3, and \citet{2021MNRAS.504..356D}, based on Gaia~DR2, included as an independent cross-check.

Centered on HD~254577 ($\alpha~(J2000) = 06^{\rm h}17^{\rm m}54\fs3$, 
$\delta~(J2000) = +22^{\circ}24^{\prime}32\farcs9$), the search region was defined by adopting a maximum plausible flight time of 10~Myr, chosen as a conservative upper bound given the estimated age of HD~254577 of $4$--$6$~Myr \citep{2026A&A...707A..50D} which combined with the 3D peculiar velocity of $\sim$30\,km\,s$^{-1}$ yields a maximum displacement of $\sim$300~pc, corresponding to a search radius of $10^{\circ}$ at a distance of 1700~pc. To constrain the line-of-sight distance, we restricted the sample to clusters with parallaxes in the range 0.5--0.7~mas, corresponding to distances of approximately 1400--2000~pc.

All three catalogs were queried via VizieR\footnote{\url{https://vizier.cds.unistra.fr/}} and gave us 60 possible open cluster candidates. A close-up on the search region and the candidate clusters within this close-up are shown in Fig.~\ref{fig:IC443fullmarked}.

\section{Monte Carlo orbit traceback methodology}

Monte Carlo traceback simulations were employed to test both the DES and the BSS for HD~254577 by propagating stellar orbits backward in time and evaluating the likelihood of a past close encounter. The statistical criterion used to assess each traceback result, and the specific simulation parameters adopted for each scenario, are described in the following subsections.

\subsection{Traceback code and reference frame}
\label{sec:framework}

We employed the numerical traceback software developed by \citet{2020MNRAS.498..899N}, which uses a fifth-order Runge--Kutta numerical integrator to propagate stellar trajectories backwards in time within a Galactic reference frame. A detailed description of the implementation and the Galactic potential models used are given in \citet{2020MNRAS.498..899N}. We adopted fixed time-steps of $10^3$\,yr for the runaway star--cluster tracebacks and $10$\,yr for the NS tracebacks.
This approach is well suited to treating timescales up to several million years and yields results consistent with those obtained using more sophisticated potential models such as given in \citet{2001AJ....122.1397H}. The Galactic reference frame is defined such that the local standard of rest (LSR) orbits the Galactic center at a distance of 8.2 kpc \citep{2019A&A...625L..10G} with a circular velocity of 233\,km\,s$^{-1}$ \citep{2023A&A...676A.134P}, while the present-day position of the Sun relative to the LSR is set to $(x,y,z)_{\odot}=(0,0,20.8)$ pc \citep{2019MNRAS.482.1417B}. The solar peculiar motion with respect to the LSR is taken to be $(U,V,W)_\odot = (10.4, 11.6, 6.1$)\,km\,s$^{-1}$ \citep{2011MNRAS.410..190T} and is added to the LSR motion when transforming from observables to Galactic Cartesian phase-space coordinates. Each simulation propagates the orbits of the star and a cluster backward in time within a model Galactic potential, accounting for observational uncertainties in proper motions, parallax, and RVs within their error intervals. From the pairs of trajectories we evaluate the distance at each time step, the smallest separation d$_{min}$ and the past time $\tau$ at which it occurred. This procedure was already successfully applied by \citet{2000ApJ...544L.133H,2001A&A...365...49H}, \citet{2009AstL...35..396B,2021AstL...47..224B}, \citet{2015MNRAS.448.3196D}, \citet{2009MNRAS.400L..99T,2010MNRAS.402.2369T,2011MNRAS.417..617T,2012PASA...29...98T,2013MNRAS.435..879T,2014MNRAS.438.3587T} and \citet{2020MNRAS.498..899N}.

\subsection{Interpretation of the \texorpdfstring{$d_{\min}$}{dmin} distribution}
\label{sec:fitting}

To evaluate whether a Monte Carlo traceback result represents a genuine past encounter or merely a chance alignment, we compared the simulated distribution of minimum separations, $d_{\min}$, with the theoretical distribution expected for the absolute difference of two 3D Gaussians, following \citet{2001A&A...365...49H} and the practical implementation described by \citet{2012PASA...29...98T}. 

If the two positions are described by two 3D Gaussian distributions with expectation values $\mathbf{m}_1$ and $\mathbf{m}_2$ and standard deviations $\sigma_1$ and $\sigma_2$, then the distribution of separations $d_{\min}$ is assumed to obey the distribution of absolute differences of two 3D Gaussians given by 
\begin{equation}
W_{3D}(\Delta) = \frac{\Delta}{\sqrt{2\pi}\mu\sigma}
\left[ \exp\left(-\frac{(\Delta-\mu)^2}{2\sigma^2}\right)
      - \exp\left(-\frac{(\Delta+\mu)^2}{2\sigma^2}\right) \right],
\label{eq:w3d}
\end{equation}
where $\Delta$ denotes the 3D separation between the two objects (here~$\Delta = d_{\min}$), $\mu = \left| \mathbf{m}_1 - \mathbf{m}_2 \right|$ is the expectation value of the separation, and $\sigma^2 = \sigma_1^2 + \sigma_2^2$ is the combined variance, which determines the width of the distribution and the position of its peak.

The probability of obtaining exactly $d_{\min}=0$ in the Monte Carlo simulations is zero, although near-zero values are expected once a sufficiently large number of runs is performed. In the special case where both objects occupied the same place in space, that is, $\mu \rightarrow 0$, Eq.~(\ref{eq:w3d}) reduces to
\begin{equation}
W_{3D,\mu\to0}(\Delta) = \frac{2\Delta^2}{\sqrt{2\pi}\sigma^3}
\exp\left(-\frac{\Delta^2}{2\sigma^2}\right).
\label{eq:w3d_mu0}
\end{equation}

Since the actual (observed) distributions deviate from this idealized model, namely in that positions are not strictly 3D Gaussian distributed, the parallax enters the position reciprocally, and the adopted RV distribution is more complex, we therefore fit the theoretical expressions only to the first part of the $d_{\min}$ histogram. Specifically, we fit up to the peak and a few bins beyond it, so that the slope and the peak are reproduced. This is because the slope and peak are determined by the subset of Monte Carlo realizations with mutually consistent sampled kinematics, whereas the extended tail towards larger $d_{\min}$ is dominated by the propagation of larger kinematic uncertainties, particularly in RV, and is therefore not expected to be well described by the simple analytic model given by Eqs.~(\ref{eq:w3d}) and (\ref{eq:w3d_mu0}). In what follows, Eqs.~(\ref{eq:w3d}) and (\ref{eq:w3d_mu0}) are therefore adapted to the first part of the $d_{\min}$ distribution, following the terminology of \citet{2012PASA...29...98T}, who distinguish this 
partial fitting procedure from a fit to the full distribution.

The parameter $\mu$ represents the most probable true separation at the time of closest approach, such that $\mu > 0$ indicates a finite closest approach and is consistent with a close fly-by, whereas $\mu = 0$ indicates spatial coincidence within the uncertainties and constitutes the expected signature of a common origin. Both forms, the free-$\mu$ adaptation (Eq.~\ref{eq:w3d}) and the $\mu = 0$ limiting case (Eq.~\ref{eq:w3d_mu0}), are applied to the first part of the $d_{\min}$ distribution. For runaway star--cluster encounters relevant to the DES, the free-$\mu$ adaptation is the appropriate diagnostic. We regard a cluster as a viable parent only if the adapted $\mu$ is below $4\,\mathrm{pc}$. This threshold is motivated by the mean half-number radius, $r_{50} \simeq 3.85\,\mathrm{pc}$, of our 60 DES cluster candidates and lies within the range of half-number radii of Galactic open clusters, for which \citet{2024NewAR..9901696C} found that 90\% are between $2$ and $6\,\mathrm{pc}$. For the runaway star-NS pair, the BSS requires spatial coincidence at the time of binary disruption, so support for the BSS requires the $\mu = 0$ form describing the first part of the $d_{\min}$ distribution, though both forms are examined for completeness.

\begin{table*}[t]
\centering
\caption{Astrometric and kinematic input parameters adopted for runaway star, the NS, and the geometric center of the SNR IC~443 in the Monte Carlo traceback runs.}
\label{tab:input_params}
\setlength{\tabcolsep}{4pt}
\small
\begin{tabular}{lccccc}
\hline\hline
\noalign{\vspace{3pt}}
\shortstack{\textbf{Object}\\~} &
\shortstack{$\boldsymbol\alpha~(J2000), \boldsymbol\delta~(J2000)$\\ ~} &
\shortstack{$\boldsymbol\mu_{\alpha}^{*}$\\\textbf{(mas\,yr$^{-1}$)}} &
\shortstack{$\boldsymbol{\mu_{\delta}}$\\\textbf{(mas\,yr$^{-1}$)}} &
\shortstack{\textbf{$\varpi$}\\\textbf{(mas)}} &
\shortstack{\textbf{RV$_{\mathrm{helio}}$}\\\textbf{(km\,s$^{-1}$)}} \\[2pt]
\hline
\noalign{\vspace{3pt}}
HD~254577 &
$06^{\rm h}17^{\rm m}54\fs3$, $+22\degr24\arcmin32\farcs9$\tablefootmark{(a)} &
$4.303 \pm 0.019$\tablefootmark{(a)} &
$-1.464 \pm 0.014$\tablefootmark{(a)} &
$0.5513 \pm 0.0175$\tablefootmark{(a)} &
$17.1 \pm 3.9$\tablefootmark{(b)} \\[3pt]
CXOU~J061705.3+222127 &
$06^{\rm h}17^{\rm m}05\fs26$, $+22\degr21\arcmin29\farcs45$\tablefootmark{(c)} &
$-22.3 \pm 33.9$\tablefootmark{(d)} &
$-0.1 \pm 33.9$\tablefootmark{(d)} &
$0.5513 \pm 0.0175$\tablefootmark{(e)} &
Maxwellian draw\tablefootmark{(f)} \\[3pt]
IC~443 geometric center &
$06^{\rm h}17^{\rm m}00^{s}$, $+22\degr34\arcmin00\arcsec$\tablefootmark{(g)} &
$0.401 \pm 0.155$\tablefootmark{(h)} &
$-1.775 \pm 0.361$\tablefootmark{(h)} &
$0.543 \pm 0.025$\tablefootmark{(h)} &
$20.7 \pm 15.0$\tablefootmark{(i)} \\[2pt]
\hline
\end{tabular}

\tablefoot{The corresponding parameters for each of the 60 candidate clusters are listed in Table~\ref{tab:app_clusters}.
\tablefoottext{a}{\citet{2016A&A...595A...1G,2023A&A...674A...1G};}
\tablefoottext{b}{\citet{2026A&A...707A..50D};}
\tablefoottext{c}{Converted from decimal degrees reported in \citet{2012ApJ...756...27L}: $\alpha = 94\fdg27190$, $\delta = +22\fdg35818$.}
\tablefoottext{d}{\citet{2015ApJ...808...84S};}
\tablefoottext{e}{No independent parallax measurement is available for the NS; the parallax of HD~254577 is therefore adopted.}
\tablefoottext{f}{The NS heliocentric RV is drawn from a Maxwellian distribution of 3D velocities \citep{2005MNRAS.360..974H}.}
\tablefoottext{g}{\citet{2025JApA...46...14G};}
\tablefoottext{h}{Mean proper motion and parallax of the 85-star group identified in the vicinity of HD~254577; the quoted uncertainties are the standard deviations of the group \citep{2026A&A...707A..50D}.}
\tablefoottext{i}{The representative mean RV of the candidate cluster sample (Sect.~\ref{sec:sim_des}) is adopted as the cluster RV, with the standard deviation as the uncertainty.}
}
\end{table*}

\subsection{Simulation parameters}
Table~\ref{tab:input_params} lists the astrometric and kinematic input parameters adopted for the runaway star, the NS, and the geometric center of IC~443 across the three sets of simulations described in Sects.~\ref{sec:sim_des}--\ref{sec:sim_bss}.

\subsubsection{HD~254577--cluster pairs (DES)}
\label{sec:sim_des}

For each of the 60 runaway--cluster pairings, $3 \times 10^{6}$ orbital traceback runs were carried out over 10\,Myr, using 10,000 integration steps with a fixed time-step of $10^{3}$ yr, yielding 10,000 discrete sampling points per orbit trajectory. This number of runs is sufficient to provide reliable estimates of close-encounter probabilities across the full multidimensional parameter space, including rare configurations. A plausible ejection event is defined as any run in which the three-dimensional Euclidean separation between the runaway star and the cluster center falls below 4\,pc:

\begin{equation*}
    \sqrt{(\Delta X)^{2} + (\Delta Y)^{2} + (\Delta Z)^{2}} \lesssim 4\,\mathrm{pc}
    \;\rightarrow\;\text{plausible ejection event}
\end{equation*}

Cluster RVs in both \citet{2024A&A...686A..42H} and \citet{2021A&A...652A.102H} catalogs are derived from the mean of member-star measurements. For 53 of the 60 candidate clusters, an insufficient number of members had available RV data for a reliable determination. For the remaining seven clusters whose catalog RV was computed from a minimum of five member stars, we derived a representative mean of $20.7$\,km\,s$^{-1}$ with a standard deviation of $15$\,km\,s$^{-1}$, also consistent with the Galactic rotation assuming a flat rotation curve with constants mentioned in Sec.~\ref{sec:framework}. This value was subsequently adopted for all clusters lacking reliable individual RV measurements. The astrometric and kinematic input parameters for each of the 60 candidate clusters were drawn from the respective source catalogs and are listed in Table~\ref{tab:app_clusters}.

\subsubsection{HD~254577--CXOU~J061705.3+222127 pair (BSS)}
\label{sec:sim_bss_ns}

For the runaway--NS pairing, $5 \times 10^{6}$ orbital traceback runs were carried out over 50\,kyr, using 5,000 integration steps with a fixed time-step of 10\,yr, yielding 5,000 discrete sampling points per orbit trajectory. This time limit was adopted conservatively, as the age of IC~443 spans roughly 4--30\,kyr in the literature, while \citet{2026A&A...707A..50D} proposed an age range of 10--20\,kyr as most plausible on the basis of NS transverse velocities of 254--539\,km\,s$^{-1}$ obtained from traceback analysis. The smaller time-step compared to the DES runs reflects the much shorter traceback timescale and the close present-day proximity of the two objects.

The NS RV was sampled from a Maxwellian distribution of total 3D velocity derived from the statistical analysis of 233 pulsars with proper-motion measurements \citep{2005MNRAS.360..974H}, which is well described by a single Maxwellian with a mean of ${\sim}400$\,km\,s$^{-1}$ and $\sigma = 265$\,km\,s$^{-1}$, consistent with the kick velocities typically imparted to NSs during core-collapse SNe.

Input parameters are sampled as Gaussians centered on the measured value with a width set by the quoted uncertainty. Since the NS proper-motion uncertainties reported by \citet{2015ApJ...808...84S} are $\pm33.9$\,mas\,yr$^{-1}$ in both components, comparable in magnitude to the measured values themselves, the effective $\pm5\sigma$ sampling range spans $\pm169.5$\,mas\,yr$^{-1}$, corresponding to transverse velocity uncertainties of up to ${\sim}1370$\,km\,s$^{-1}$ at the adopted distance of 1.7\,kpc, causing the $d_{\min}$ distribution to reflect the large input uncertainties rather than the underlying kinematics. A second set of $5 \times 10^{6}$ runs was therefore carried out with identical parameters except that the NS proper-motion uncertainties were reduced by a factor of five to $\pm6.78$\,mas\,yr$^{-1}$ per component; the motivation and interpretation of this choice are discussed in Sect.~\ref{sec:res_bss_ns}.

\subsubsection{NS--SNR geometric center pair (BSS)}
\label{sec:sim_bss}

To complement the NS--runaway traceback described in Sect.~\ref{sec:sim_bss_ns}, a separate set of $5 \times 10^{6}$ orbital traceback runs was carried out for the NS--SNR center pair over 50\,kyr, using 5\,000 integration steps with a fixed time-step of 10\,yr. This test was included to examine whether the NS trajectory is more naturally consistent with an origin at the geometric center of IC~443 or at the explosion site implied by the traceback of HD~254577, since the strongly asymmetric shell of IC~443 means that the geometric center of the remnant need not coincide with the true SN explosion site \citep{2026A&A...707A..50D}. Comparing the $d_{\min}$ distributions from both BSS simulations therefore allows a direct assessment of which origin site is kinematically favored by the NS proper motion. As in Sect.~\ref{sec:sim_bss_ns}, a second set of $5 \times 10^{6}$ runs was additionally carried out with the NS proper-motion uncertainties reduced by a factor of five, for the same reasons outlined in that section.

The position adopted for the SNR center is the geometric center of IC~443 \citep{2025JApA...46...14G}. Since no direct systematic kinematic measurements are available for the SNR itself, its proper motion and parallax were represented by the mean values of the 85-star group identified in the vicinity of HD~254577 by \citet{2026A&A...707A..50D}, as listed in Table~\ref{tab:input_params}. The heliocentric RV of the SNR center was set to $20.7 \pm 15$\,km\,s$^{-1}$, adopting the representative mean derived from the candidate cluster sample (Sect.~\ref{sec:sim_des}).

\section{Results}
\subsection{Traceback results for the DES}

Among the 60 open cluster candidates, two clusters for which the smallest $d_{\mathrm{min}}$ of all orbits falls below 4\,pc are identified in the Monte Carlo traceback simulations: Theia~6999 and OC~0310 (see Table~\ref{tab:top15_clusters}). However, as discussed in Sect.~\ref{sec:fitting}, the global minimum of the $d_{\min}$ distribution alone does not constitute evidence for a genuine past encounter. The shape of the full $d_{\min}$ distribution, and in particular the result of adapting Eq.~\ref{eq:w3d} to its first part, is the primary diagnostic.

\begin{table}
\captionsetup{labelfont=bf}
\caption{Candidate clusters ranked by smallest minimum 3D separation ($d_{\min}$) of all orbits from HD~254577 in the Monte Carlo traceback simulations.}
\label{tab:top15_clusters}
\setlength{\tabcolsep}{8pt}
\centering
\begin{tabular}{lccc}
\hline\hline
\noalign{\vspace{3pt}}
Cluster & $d_{\mathrm{min}}$\tablefootmark{(a)} (pc) & $\tau_{\rm min}$ (Myr) & $\log$(age[yr]) \\
\noalign{\vspace{3pt}}
\hline
\noalign{\vspace{3pt}}
Theia 6999 & $0.203$ & $4.56$ & $7.44$ \\[2pt]
OC 0310 & $2.179$ & $0.53$ & $7.32$ \\[2pt]
UBC 1305 & $5.687$ & $0.38$ & $7.30$ \\[2pt]
CWNU 2157 & $6.459$ & $3.07$ & $7.80$ \\[2pt]
HSC 1502 & $6.851$ & $0$\tablefootmark{(b)} & $7.70$ \\[2pt]
\hline
\end{tabular}
\tablefoot{
 The time of closest approach $\tau_{\mathrm{min}}$ is measured backwards from the present epoch.
\tablefoottext{a}{The smallest $d_{\mathrm{min}}$ obtained out of all the runs for each pair.}
\tablefoottext{b}{Minimum separation is reached at the present epoch; the star and cluster were receding from each other throughout the entire traceback
period, indicating no past close encounter.}}
\end{table}

\begin{figure}
\centering
\includegraphics[width=\columnwidth]{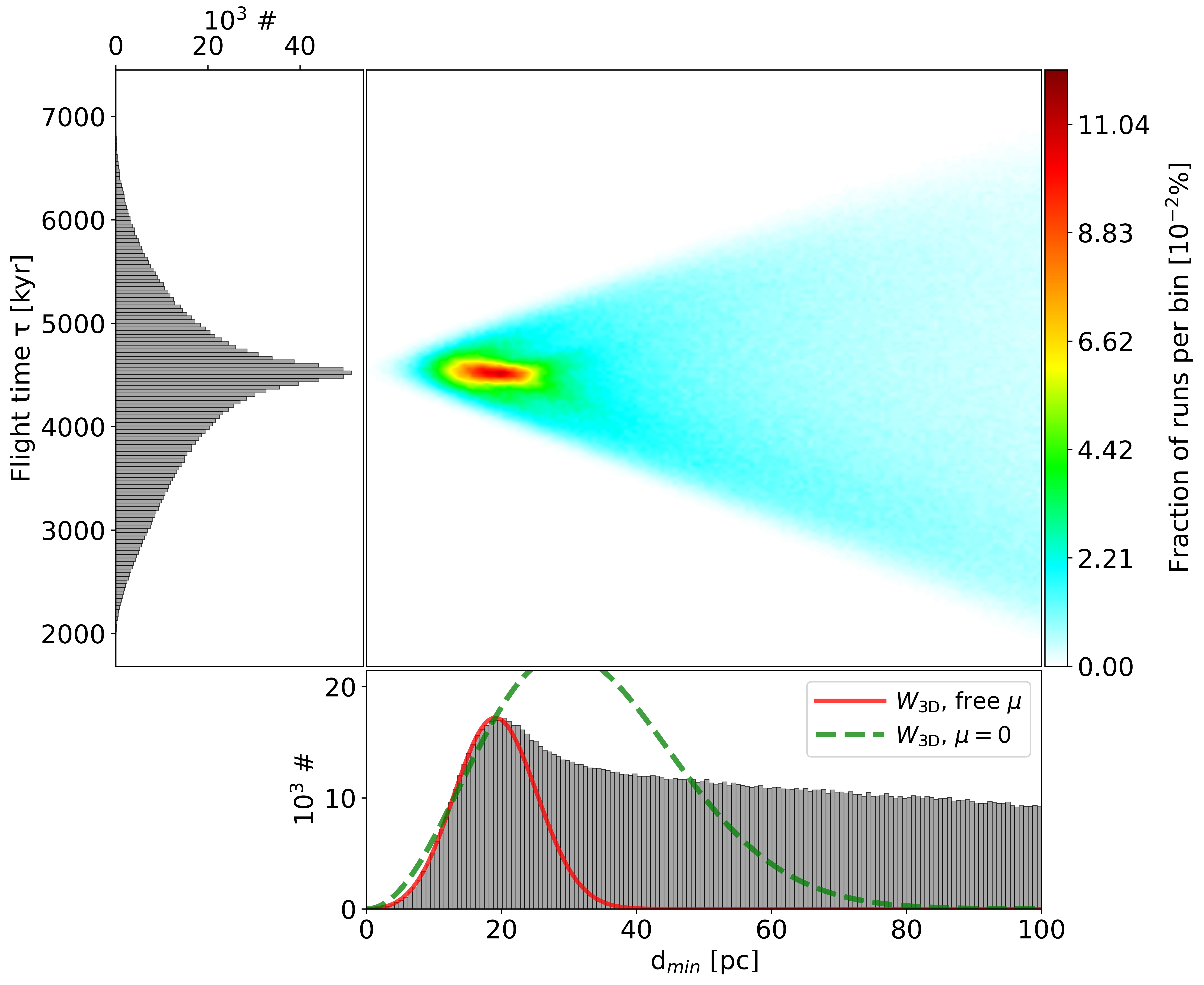}
\caption{The distributions of $d_{\mathrm{min}}$ and the corresponding flight time $\tau$ are shown for the HD~254577--Theia~6999 (DES) pair. Together with the two-dimensional $d_{\mathrm{min}}$--$\tau$ density map, they illustrate the degree of kinematic correlation between the two objects. The red solid line shows the best-fitting free-$\mu$ solution of Eq.~\ref{eq:w3d} with $\mu = 16.89$\,pc and $\sigma = 4.54$\,pc; the green dashed line shows the $\mu = 0$ limiting case solution of Eq.~\ref{eq:w3d_mu0}. Only 916 out of $3 \times 10^{6}$ runs satisfy $d_{\mathrm{min}} < 4$\,pc (0.03\%). Since $\mu \simeq 17$\,pc, is well above the 4\,pc plausibility threshold, the rare runs with $d_{\mathrm{min}} < 4$\,pc are kinematically inconsistent configurations rather than a genuine encounter, making Theia~6999 not a viable parent cluster.}
\label{fig:HDtheia6999}
\end{figure}

Theia~6999 produces the smallest minimum across all clusters runs, with $d_{\min} = 0.203$\,pc. Of the $3 \times 10^6$ Monte Carlo realizations, only 916 (0.03\%) satisfy the $d_{\min} < 4$\,pc criterion. Inspection of the $d_{\min}$ histogram (Fig.~\ref{fig:HDtheia6999}) reveals that the distribution does not peak near the global minimum nor under 4\,pc, with the peak instead lying at approximately 20.5\,pc, where the free-$\mu$ adaptation, Eq.~\ref{eq:w3d}, applied to the first part of the distribution yields $\mu = 16.89$\,pc with $\sigma = 4.54$\,pc. This indicates that the most probable true separation between the runaway star and Theia~6999 was $\sim$17\,pc, and that the few runs satisfying $d_{\min} < 4$\,pc represent rare, kinematically inconsistent Monte Carlo configurations rather than a genuine close encounter. Furthermore, the flight-time distribution peaks at $\tau \approx 4.6$\,Myr, while the catalog age of Theia~6999 is $\log(\mathrm{age[yr]}) = 7.44^{+0.20}_{-0.24}$, corresponding to approximately $27.4^{+16.1}_{-11.3}$\,Myr. An ejection occurring $\sim$4.6\,Myr ago from a cluster of this age is inconsistent with the DES, which is most efficient during the first $\sim$3\,Myr of cluster evolution \citep{2016A&A...590A.107O}. Theia~6999 is therefore excluded as a viable parent cluster on both statistical and astrophysical grounds.

\begin{figure}
\centering
\includegraphics[width=\columnwidth]{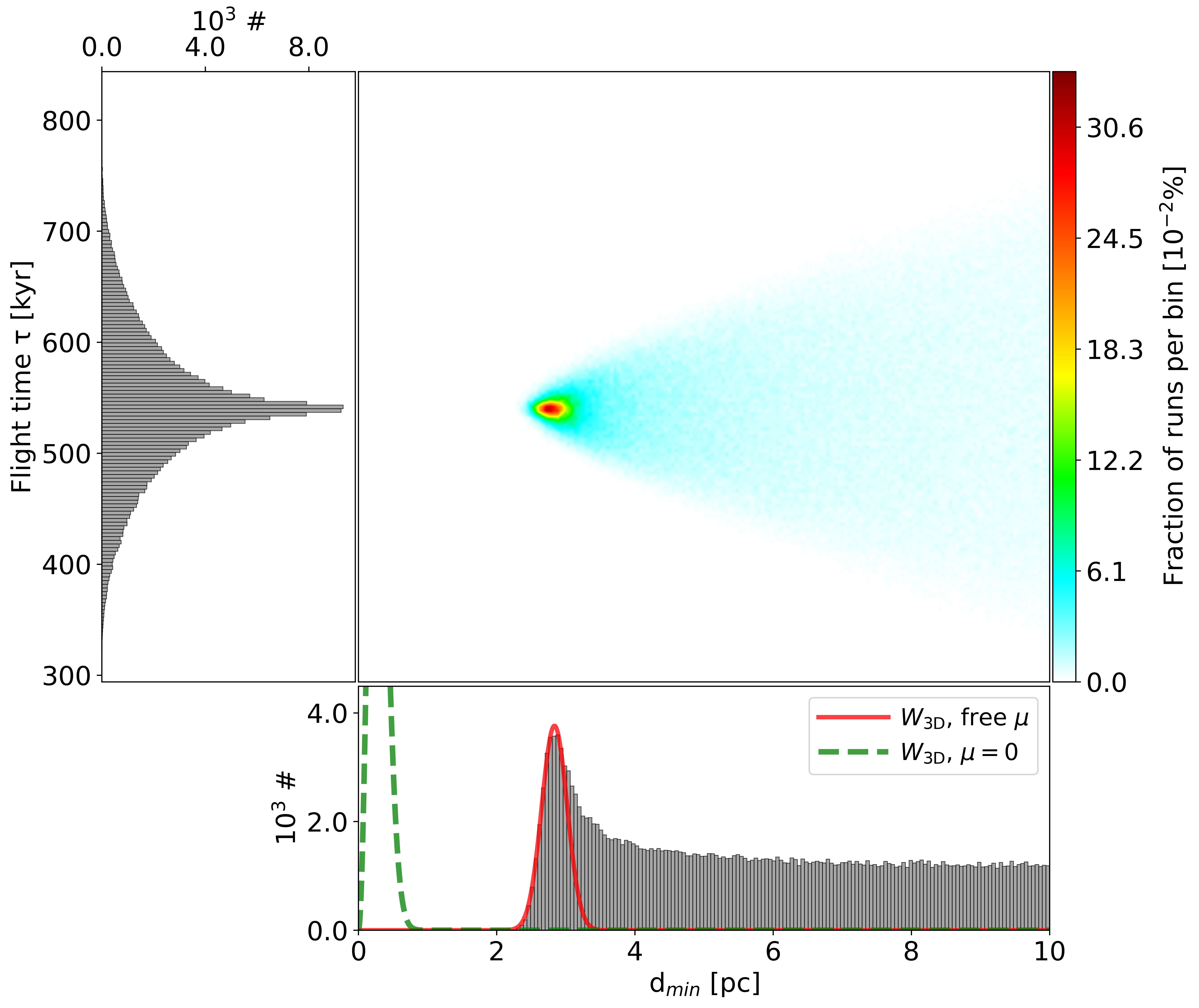}
\caption{Same as Fig.~\ref{fig:HDtheia6999}, but for the HD~254577--OC~0310 (DES)
pair. The free-$\mu$ solution yields $\mu = 2.8248$\,pc and $\sigma = 0.1306$\,pc; the $\mu = 0$ limiting case does not fit. 76\,604 out of $3 \times 10^{6}$ runs satisfy $d_{\mathrm{min}} < 4$\,pc (2.55\%). The fitted $\mu$ falls below the adopted 4\,pc threshold, and the two-dimensional density map confirms that the highest-density region coincides with this closest approach, indicating a well-constrained and kinematically plausible encounter.}
\label{fig:HDOC0310}
\end{figure}

Of the remaining 59 clusters, OC~0310 is the only one to satisfy the kinematic plausibility criterion. In the $3 \times 10^6$ Monte Carlo realizations, 76\,604 runs (2.55\%) yield $d_{\min} < 4$\,pc with the minimum separation of all orbits being 2.179\,pc. The $d_{\min}$ histogram shows a distinct concentration of runs near 2.5--3\,pc, with the peak bin at $d_{\min} \simeq 2.88$\,pc and the corresponding flight-time distribution peaking at $\tau \simeq 535$\,kyr (see Fig.~\ref{fig:HDOC0310}). As expected, the $\mu = 0$ solution of Eq.~\ref{eq:w3d_mu0} does not describe the first part of the distribution. On the other hand, the free-$\mu$ adaptation of Eq.~\ref{eq:w3d} reproduces the first part of the histogram well and yields $\mu = 2.825$\,pc with $\sigma = 0.13$\,pc, indicating that the closest approach between the runaway star and OC~0310 is well constrained. Since this value remains below our adopted plausibility threshold of 4\,pc, OC~0310 satisfies the kinematic criterion for a possible parent cluster. The two-dimensional density map in the $(d_{\min},\,\tau)$ plane confirms that the highest density is concentrated at the same location, around $d_{\min} \simeq 2.8$\,pc and $\tau \simeq 535$\,kyr, showing that the most probable minimum separation and flight time correspond to the same group of traceback solutions.

However, the astrophysical plausibility of this association for DES appears weak. In the \citet{2024A&A...686A..42H} catalog, OC~0310 has been estimated to have an age of $\log(\mathrm{age[yr]})\,=\,7.32^{+0.19}_{-0.20}$. If the runaway star had been ejected only $\sim$0.54\,Myr ago, the implied ejection would have occurred long after the cluster had passed through the phase in which DES is viable. The catalog age alone, therefore, already disfavors a genuine DES origin. Nevertheless, since OC~0310 is the only cluster that satisfies the kinematic criterion, we examined its stellar population in greater detail through an independent membership analysis, isochrone fitting on CMDs, and spectroscopy of its brightest members in order to determine its age independently.

\subsection{Photometric and spectroscopic analysis of OC~0310}
\label{sec:oc0310_analysis}

Given that OC~0310 emerged as the only viable parent cluster candidate for DES, we analyzed its stellar population using Gaia~DR3 astrometry and photometry. Stars brighter than $G < 18$~mag were selected within a conservative search radius of 10~arcmin around the cluster center, corresponding to $\sim$5~pc at the cluster distance and larger than the $r_{50} = 3$~pc reported by \citet{2024A&A...686A..42H}, with a parallax significance greater than 4, and retained those with consistent $\mu_{\alpha}^{*}$, $\mu_{\delta}$, and geometric distance \citep{2021AJ....161..147B}, while excluding outliers. This resulted in a final sample of 53 likely members. The resulting geometric distance of the cluster is $1781^{+157}_{-200}$ pc, where the uncertainties are the mean of the 16th and 84th percentile confidence limits across all member stars. The cluster has a mean proper motion of $\mu_{\alpha}^* = 0.301 \pm 0.22$\,mas\,yr$^{-1}$ and $\mu_{\delta} = -1.939 \pm 0.32$\,mas\,yr$^{-1}$, where the quoted uncertainties are the standard deviations, corresponding to a velocity dispersion of 1.88 and 2.69\,km\,s$^{-1}$ at a distance of 1781 pc. The mean proper motion components and distance derived from our 53-member sample are consistent with the values reported by \citet{2024A&A...686A..42H} for their stricter 18-member cluster sample (see Table~\ref{tab:OC0310}).

\begin{figure*}
    \centering
    \includegraphics[width=0.49\textwidth]{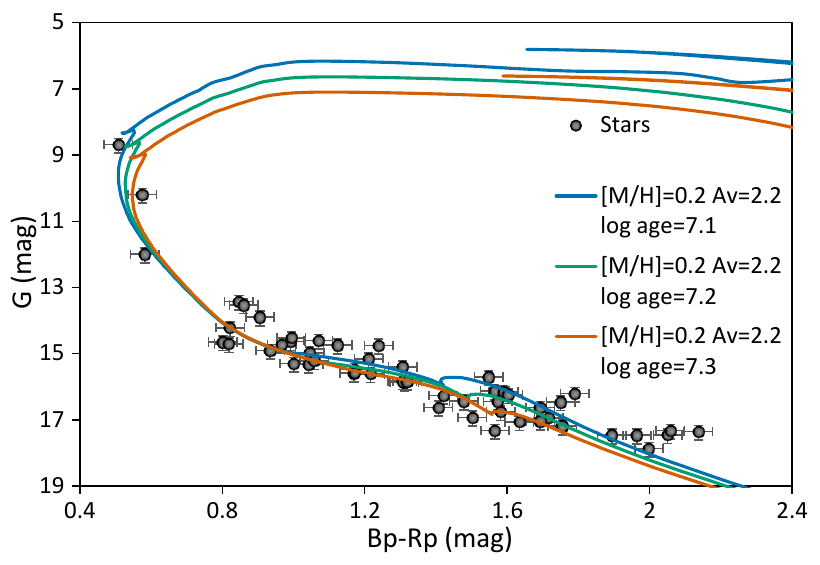}
    \hfill
    \includegraphics[width=0.49\textwidth]{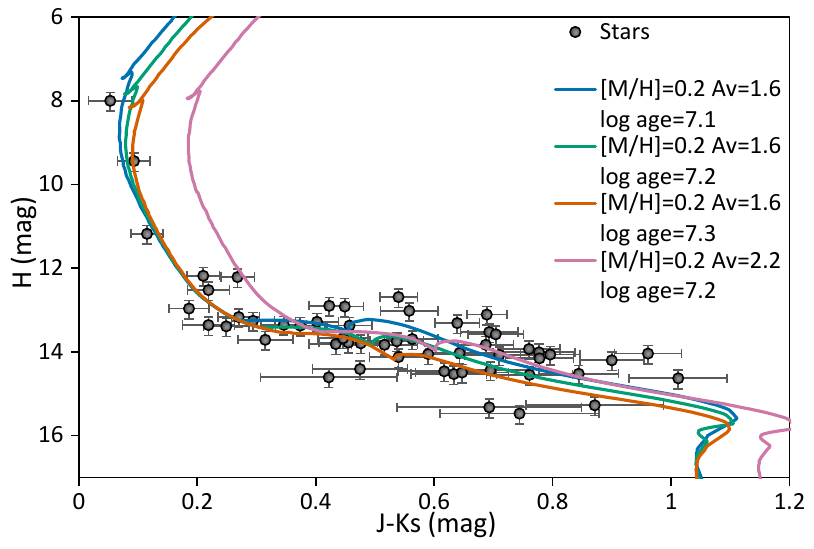}
    \caption{Color--magnitude diagrams (CMDs) of the 53 likely members of OC~0310 (grey circles), overlaid with PARSEC isochrones \citep{2012MNRAS.427..127B,2014MNRAS.444.2525C,2015MNRAS.452.1068C,2014MNRAS.445.4287T}. All isochrones assume a distance of $d = 1781$~pc. \textit{Left:} Gaia $G$ vs.\ $G_\mathrm{BP} - G_\mathrm{RP}$ CMD showing the sensitivity to age, with three isochrones at fixed $[\mathrm{M/H}] = +0.2$ and $A_V = 2.2$~mag but varied log(age). \textit{Right:} 2MASS $H$ vs.\ $J - K_s$ CMD with four isochrones at fixed $[\mathrm{M/H}] = +0.2$; three isochrones adopt $A_V = 1.6$~mag but varied log(age), while a fourth isochrone with $A_V = 2.2$~mag (the best-fitting value from the Gaia CMD) is shown for comparison. The two brightest stars are LR~Gem and BD+22~1244.}
    \label{fig:OC0310CMD}
\end{figure*}

We constructed optical and NIR CMDs for the likely members of OC~0310, using Gaia DR3 photometry for the \(G\) versus \(G_{\rm BP}-G_{\rm RP}\) CMD and 2MASS photometry for the \(H\) versus \(J-K_s\) CMD \citep{2006AJ....131.1163S}. We produced theoretical isochrones with the CMD 3.9\footnote{\url{https://stev.oapd.inaf.it/cgi-bin/cmd_3.9}} website using the ``PARSEC 1.2S'' stellar evolutionary tracks \citep{2012MNRAS.427..127B,2014MNRAS.444.2525C,2015MNRAS.452.1068C,2014MNRAS.445.4287T}, for metallicities around solar, $[{\rm M/H}] = -0.2$ and $+0.2$, bolometric corrections from \citet{2008A&A...482..883M,2008PASP..120..583G}, and the extinction curve from \citet{1989ApJ...345..245C,1994ApJ...422..158O} with an extinction law $R_V = 3.1$. We used the canonical two-part power-law initial mass function from \citet{2013pss5.book..115K} to compute the stellar occupation and masses along the isochrones. For the optical CMD, we adopted the Gaia EDR3 photometric system \citep{2021A&A...649A...3R}, while for the NIR CMD we used the 2MASS photometric system \citep{2003AJ....126.1090C}. We explored a grid of isochrones spanning different ages and extinction values and determined the best-fitting solutions from the observed stellar sequence.

The resulting best-fitting isochrones are shown in Fig.~\ref{fig:OC0310CMD} for the Gaia CMD and the 2MASS $JHK_s$ CMD. The Gaia CMD is best reproduced by an isochrone with $\log(\mathrm{age[yr]}) = 7.2 \pm 0.1$, $A_V = 2.2 \pm 0.1$ mag and $[\mathrm{M/H}] = 0.2 \pm 0.2$. The NIR CMD is best fitted by an isochrone with $\log(\mathrm{age[yr]}) = 7.2 \pm 0.1$, $[\mathrm{M/H}] = 0.2 \pm 0.2$ and $A_V = 1.6 \pm 0.1$ mag (Table~\ref{tab:OC0310}). Both CMDs give a consistent age for OC~0310, but they favor slightly different extinctions, with the NIR CMD requiring a lower $A_V$ than the Gaia CMD. This may suggest that a standard extinction law with $R_V=3.1$ does not fully capture the dust properties along this line of sight in the complex environment toward IC~443 \citep{2021MNRAS.505..283F,2024MNRAS.532.2570B}, although differential reddening and band-dependent systematics may also play a role.

\begin{table}
\caption{\raggedright Parameters of cluster OC~0310.}
\label{tab:OC0310}
\centering
\small
\renewcommand{\arraystretch}{1.3}
\begin{tabular}{lcc}
\hline\hline
Parameter & Catalog & This work \\
\hline
\noalign{\vspace{3pt}}
$\alpha\,(J2000)$ & $06^{\rm h}15^{\rm m}18\fs73$\tablefootmark{(a)} & ... \\
$\delta\,(J2000)$ & $+22\degr16\arcmin03\farcs91$\tablefootmark{(a)} & ... \\
$\varpi$ (mas)          & $0.5328 \pm 0.0232$\tablefootmark{(a)} & $0.5397 \pm 0.0306$ \\
$\mu_{\alpha}^{*}$ (mas\,yr$^{-1}$) & $0.2803 \pm 0.0135$\tablefootmark{(a)} & $0.3012 \pm 0.2235$  \\
$\mu_{\delta}$ (mas\,yr$^{-1}$)  & $-1.8250 \pm 0.0218$\tablefootmark{(a)} & $-1.9386 \pm 0.3191$ \\
$\log$(age[yr])         & $7.32^{+0.19}_{-0.20}$\tablefootmark{(a)} & $7.2 \pm 0.1$ \\
$A_V$ (mag)             & $1.93^{+0.19}_{-0.21}$\tablefootmark{(a)} & $2.2 \pm 0.1$; $1.6 \pm 0.1$\tablefootmark{(b)} \\
$[\mathrm{M/H}]$        & $0.12$\tablefootmark{(c)} & $0.2 \pm 0.2$ \\
\hline
\end{tabular}
\tablefoot{
\tablefoottext{a}{\citet{2024A&A...686A..42H};}
\tablefoottext{b}{From isochrone fitting to the Gaia and the 2MASS CMDs, respectively.}
\tablefoottext{c}{Converted from $Z = 0.020$ \citep{2022A&A...660A...4H} adopting $Z_\odot = 0.01524$ \citep{2012MNRAS.427..127B}.}
}
\end{table}

To further constrain the cluster properties, we analyzed the two brightest members, LR~Gem ($G = 8.7$\,mag) and BD+22~1244 ($G = 10.2$\,mag), spectroscopically, adopting a procedure similar to that used by \citet{2026A&A...707A..50D}. The astrometric parameters of both stars are listed in Table~\ref{tab:app_OC0310_members}, and their proper motions and parallaxes ($\mu_{\alpha}^{*}$, $\mu_{\delta}$, $\varpi$) are consistent with the cluster parameters derived in Table~\ref{tab:OC0310}. We obtained spectra of these 2 stars with the Fibre Linked \'Echelle Astronomical Spectrograph (FLECHAS; \citealt{2014AN....335..417M}) at the 90\,cm Schmidt telescope of the University Observatory Jena. FLECHAS covers the wavelength interval 3900--8100\,\AA\ and delivers a resolving power of $R \sim 7000$ for $2\times2$ pixel binning. Right before each science exposure, three arc frames (Th--Ar lamp) and three flat-field frames (Tungsten lamp) were recorded for calibration.
All spectra were processed in the IRAF environment \citep{1986SPIE..627..733T} following the same procedure described in \citet{2026A&A...707A..50D}.

We also used the archival low-resolution spectrum of LR~Gem from the Large Sky Area Multi-Object Fiber Spectroscopic Telescope (LAMOST; \citealt{2012RAA....12.1197C}), also known as the Guo Shoujing Telescope, which is a 4.9-meter wide-field active reflecting Schmidt telescope at Xinglong Station of the National Astronomical Observatories of China with a field of view of about \(5^\circ\) and 4000 fibers distributed over the focal surface. The LAMOST low-resolution mode has a spectral resolution of R $\sim$ 1800 and covers a wavelength range of 3700--9000\,\AA. We retrieved the spectrum from the LAMOST website\footnote{\url{https://www.lamost.org/dr10/v2.0/}} and normalized it in the IRAF environment.

For the atmospheric analysis of LR~Gem, we compared the normalized LAMOST spectrum with non-local thermodynamic equilibrium (NLTE), line-blanketed, plane-parallel synthetic spectra calculated from the TLUSTY model atmospheres\footnote{\url{http://tlusty.oca.eu/Tlusty2002/tlusty-frames-BS06.html}} \citep{1995ApJ...439..875H}. The available models assume solar metallicity and micro-turbulence velocities of \(\xi=10\) and \(\xi=2\) km\,s\(^{-1}\), with grid steps of 1\,000\,K in effective temperature and 0.25 dex in \(\log g\); we adopted these grid intervals as the uncertainties of the derived parameters. The synthetic spectra were broadened by both the instrumental profile and rotational broadening.

Rotational broadening was applied using the prescription of \citet{2005oasp.book.....G}, adopting a linear limb-darkening coefficient of \(\epsilon=0.6\) and projected rotational velocities between 50 and 200 km\,s\(^{-1}\) in steps of 10 km\,s\(^{-1}\). This two-step broadening procedure allows the synthetic spectra to reproduce the observed core--wing structure of the Balmer lines, whose Stark-broadened wings are especially sensitive to surface gravity. We determined the surface gravity from the H\(\gamma\) (\(\lambda4340\)) wings by visual comparison, while the effective temperature was constrained by comparing the relative strengths of Si\,{\sc iv} (\(\lambda4089\)) to Si\,{\sc iii} (\(\lambda4553\)) and of He\,{\sc ii} (\(\lambda4686\)) to He\,{\sc i} (\(\lambda4713\)). In practice, the temperature estimates from the silicon and helium diagnostics agree to within about \(\pm1\,000\) K.

\begin{figure*}
\centering
\includegraphics[width=0.495\textwidth, height=5.25cm]{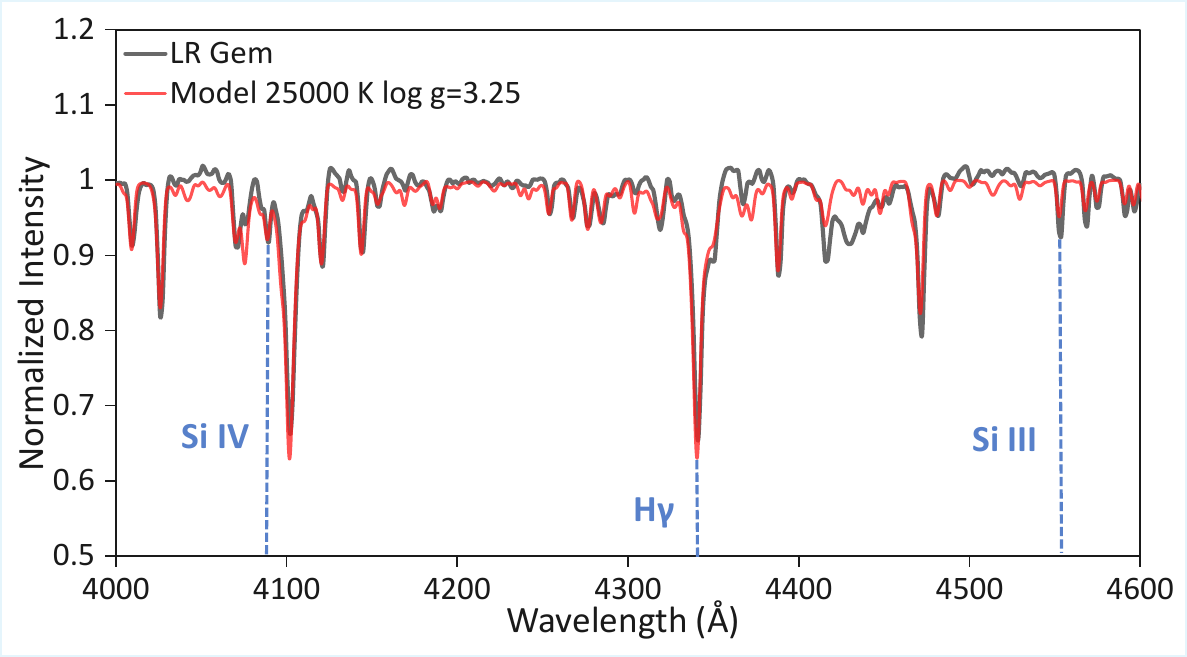}
\includegraphics[width=0.495\textwidth, height=5.25cm]{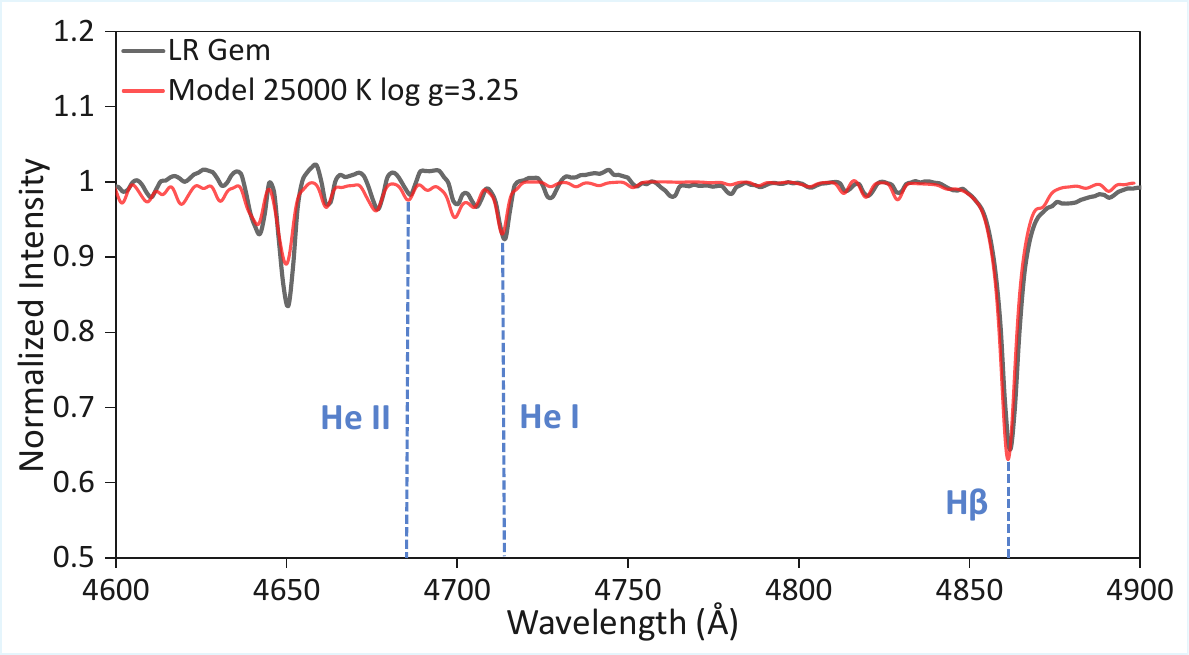}
\caption{LAMOST spectrum of LR~Gem overlaid with the best-fitting model spectrum. The model has $T_{\mathrm{eff}} = 25\,000$\,K, $\log (g\,[\mathrm{cm\,s}^{-2}]) = 3.25$, $v\sin i = 150$\,km\,s$^{-1}$, and $\xi = 2$\,km\,s$^{-1}$. \textit{Left:} Wavelength range of $4000-4600$\,\AA. The spectrum is consistent with the $T_{\mathrm{eff}} = 25\,000$\,K model at the Si\,{\sc iv} $\lambda$4089/ Si\,{\sc iii} $\lambda$4553 ratio. \textit{Right:} Wavelength range of $4600-4900$\,\AA. The spectrum is once again consistent with the $T_{\mathrm{eff}} = 25\,000$\,K model at the He\,{\sc ii} (\(\lambda4686\))/ He\,{\sc i} (\(\lambda4713\)) ratio.}
\label{fig:LRGem}
\end{figure*}

The best-fitting TLUSTY model for the LAMOST spectrum of LR~Gem yields $T_{\rm eff} = 25\,000 \pm 1\,000$~K and $\log(g\,\rm{[cm\,s^{-2}]}) = 3.25 \pm 0.25$ (Fig.~\ref{fig:LRGem}). For comparison, the average isochrone prediction is \mbox{$T_{\rm eff} = 23\,500\pm 1\,500$~K}, $\log(g\,\rm{[cm\,s^{-2}]}) = 3.45\pm 0.15$, and a present-day mass of $13.5^{+1.5}_{-1.0}\,\rm{M}_{\odot}$ at the position of LR~Gem in the CMD. The spectroscopic and isochronal parameters are comparable within their combined uncertainties. This agreement provides independent support for the age of $\log(\mathrm{age[yr]}) = 7.2 \pm 0.1$ derived from the CMD fitting.

The same TLUSTY-based analysis was also applied to the normalized FLECHAS spectra of LR~Gem and BD+22~1244, yielding atmospheric parameters for LR~Gem consistent with those derived from the LAMOST spectrum. For BD+22~1244, the analysis yields $T_{\rm eff} = 23\,000 \pm 1\,000$~K and $\log(g\,\rm{[cm\,s^{-2}]}) = 3.75 \pm 0.25$, with $\xi = 2$~km\,s$^{-1}$. At the position of BD+22~1244 in the CMD, the average isochrone prediction is $T_{\rm eff} = 23\,000\pm 1\,000$~K, $\log(g\,\rm{[cm\,s^{-2}]}) = 3.85\pm0.1$, and a present-day mass of $9.8^{+0.2}_{-0.2}\,\rm{M}_{\odot}$. These values agree with the spectroscopically derived parameters within their uncertainties, providing further support for the membership of both stars in OC~0310 and for the derived cluster age.

\begin{table}
\caption{Heliocentric radial velocity measurements of LR~Gem and BD+22~1244.}
\label{tab:rv_measurements}
\centering
\setlength{\tabcolsep}{6pt}
\renewcommand{\arraystretch}{1.15}
\begin{tabular}{lcccc}
\hline\hline
Date & MJD & S/N & DIT & RV$_\mathrm{helio}$ (km\,s$^{-1}$) \\
\hline \\[-11.3pt]
LR~Gem \\
\hline
13 Oct. 2025 & 60962.0 & 250 & ~~~~1800\tablefootmark{(a)} & $82.0 \pm 6.1$ \\
10 Apr. 2026 & 61140.8 & 218 & 2400 & $68.5 \pm 7.7$ \\
23 Apr. 2026 & 61153.8 & 280 & 2400 & $82.2 \pm 7.7$ \\
24 Apr. 2026 & 61154.8 & 230 & 2400 & $16.6 \pm 6.7$ \\
\hline \\[-11pt]
BD+22~1244 \\
\hline
14 Oct. 2025 & 60962.1 & 127 & ~~~~1800\tablefootmark{(a)} & $23.5 \pm 2.6$ \\
26 Apr. 2026 & 61156.8 & 106 & 2400 & $20.8 \pm 2.8$ \\
28 Apr. 2026 & 61158.8 & 100 & 2400 & $20.8 \pm 3.2$ \\
29 Apr. 2026 & 61159.8 & 105 & 2400 & $19.1 \pm 2.6$ \\
30 Apr. 2026 & 61160.8 & 127 & 2400 & $20.2 \pm 3.7$ \\
\hline
\end{tabular}
\tablefoot{\sloppy The quoted RV uncertainties are derived from the standard deviation of the line-to-line scatter. The signal-to-noise (S/N) ratio per binned pixel was obtained near 6500 $\AA$. MJD = JD - 2400000.5. The detector integration time (DIT) is in seconds; NDIT (number of DITs) is 3 for observations marked with \tablefoottext{a} a\kern-0.25em nd 1 otherwise.
}
\end{table}

RVs were measured from multiple FLECHAS spectra of LR~Gem and BD+22~1244, obtained over several epochs using $2\times2$ binning (Table~\ref{tab:rv_measurements}). For both stars, we measured the RV from the He\,{\sc i} $\lambda4713.1$ line, the He\,{\sc i} $\lambda5875.6$ triplet, the H$\alpha$ $\lambda6562.8$ line, and the He\,{\sc i} $\lambda6678.1$ line, by fitting Gaussian profiles to the line cores using the task \texttt{splot} in IRAF. For BD+22~1244, we derive a weighted mean heliocentric RV of $\mathrm{RV}_{\mathrm{helio}} = 21.0 \pm 1.4\,\mathrm{km\,s^{-1}}$; the unweighted mean RV is $20.9\,\mathrm{km\,s^{-1}}$, with a standard deviation of $1.61\,\mathrm{km\,s^{-1}}$. The RV of BD+22~1244 remains stable across all epochs, whereas that of LR~Gem varies significantly, suggesting a spectroscopic binary nature. Owing to the limited number of RV measurements for LR~Gem, its orbital parameters are not uniquely constrained. Nevertheless, well-fitting orbital solutions were obtained when the systemic velocity was fixed to $\gamma = 21\,\mathrm{km\,s^{-1}}$, consistent with the mean RV of BD+22~1244, and adopting a circular orbit. The found well fitting circular orbital solutions have periods ranging from 4 to 7 days, minimum masses of the companion star between 2.9 and $4.8\,\rm{M}_{\odot}$, and minimum semi-major axes between 28 to $39\,\rm{R}_{\odot}$. Additional RV measurements are needed to break this period degeneracy and obtain a unique orbital solution.

To further verify the age of OC~0310, we searched for OB-type runaway candidates within $10^{\circ}$ of the cluster that may have been dynamically ejected at an earlier epoch, identifying 12 candidates. Monte Carlo tracebacks against OC~0310 yielded no plausible past encounter for any of these stars, implying that no star more evolved than LR~Gem need be accounted for in the isochrone fitting, further consolidating the derived cluster age of $\sim$16\,Myr. Therefore, OC~0310 is excluded as a viable DES birthplace for HD~254577.

\subsection{Traceback results for the BSS}
\label{sec:bss}

Having established that DES origin for HD~254577 is unlikely, we now turn to the BSS and present the results of the Monte Carlo tracebacks for the HD~254577--NS pair and the NS relative to the geometric center of IC~443.

\begin{figure*}
\centering
\begin{subfigure}{0.48\textwidth}
    \includegraphics[width=\columnwidth]{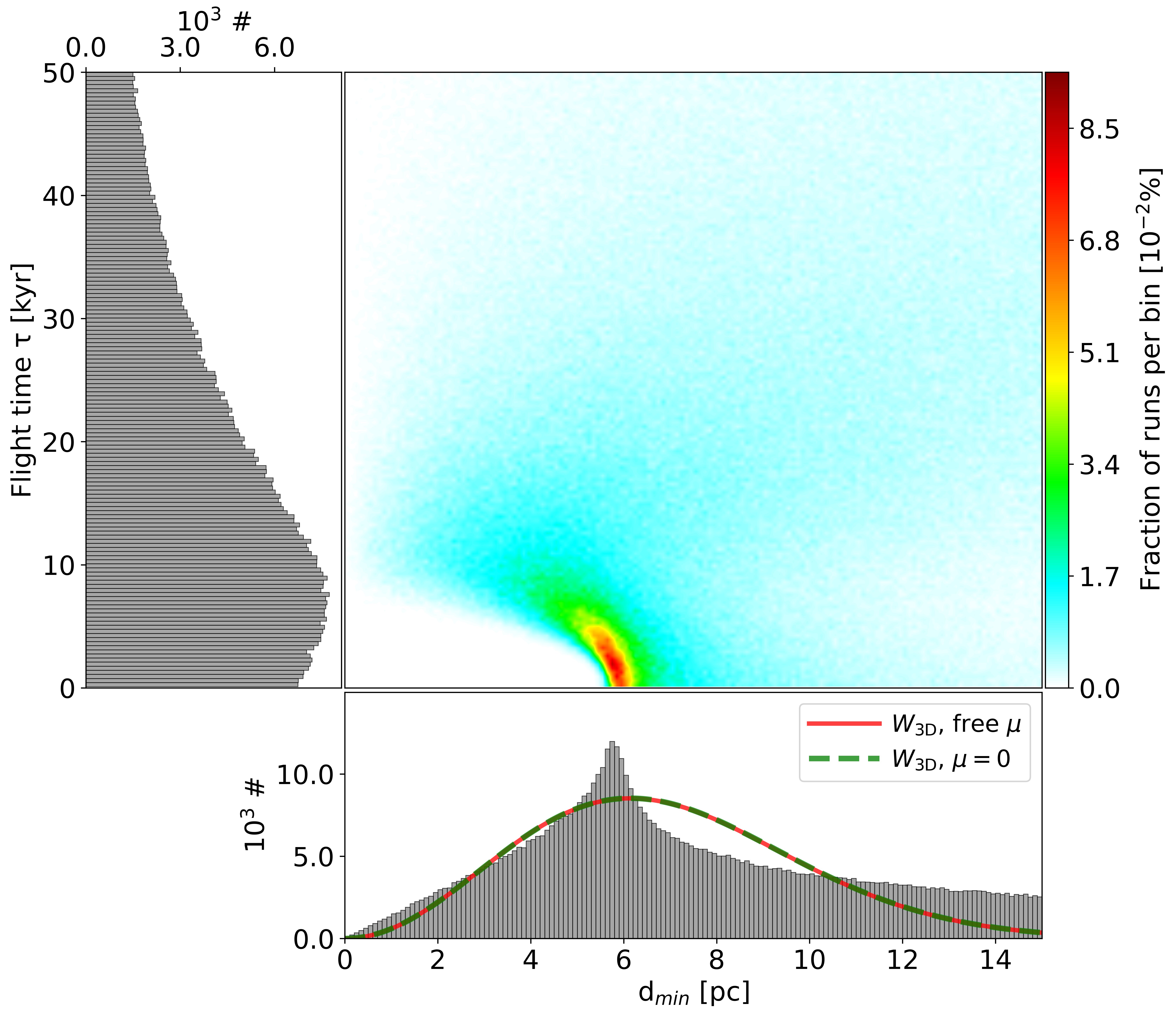}
    \caption{}
    \label{fig:NSHD}
\end{subfigure}\hfill
\begin{subfigure}{0.48\textwidth}
    \includegraphics[width=\columnwidth]{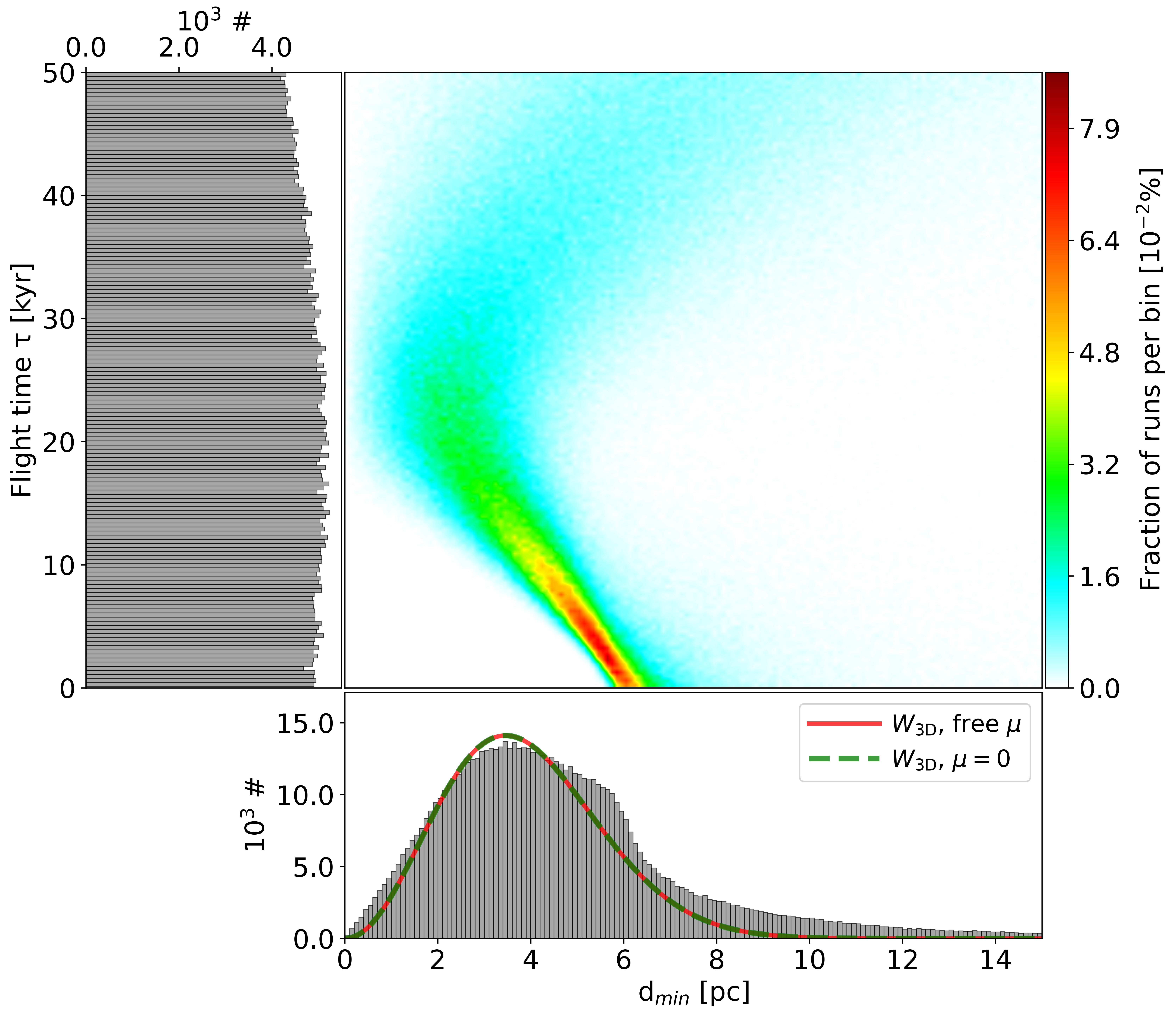}
    \caption{}
    \label{fig:NSHDerr5}
\end{subfigure}

\begin{subfigure}{0.48\textwidth}
    \includegraphics[width=\columnwidth]{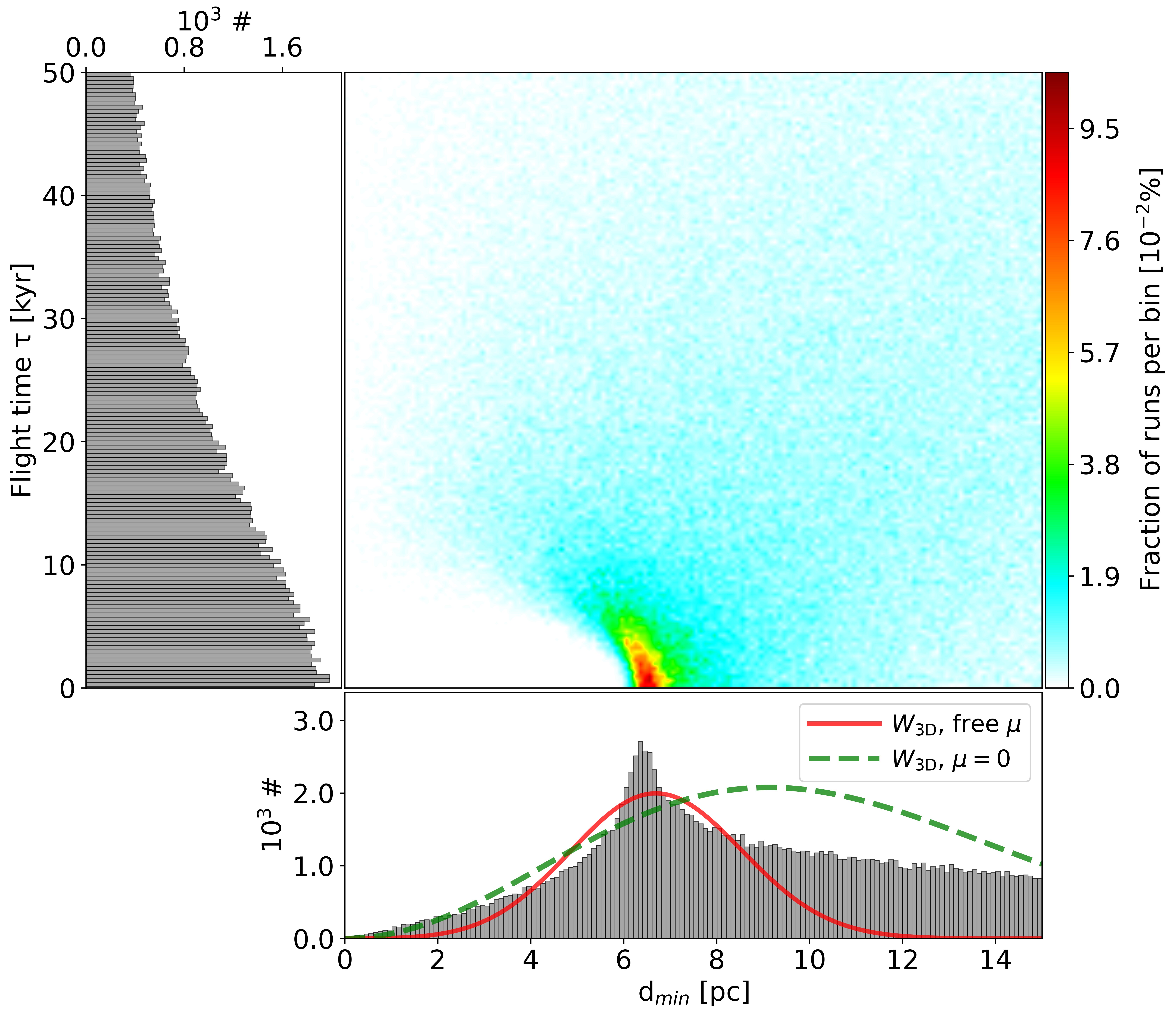}
    \caption{}
    \label{fig:NSSNR}
\end{subfigure}\hfill
\begin{subfigure}{0.48\textwidth}
    \includegraphics[width=\columnwidth]{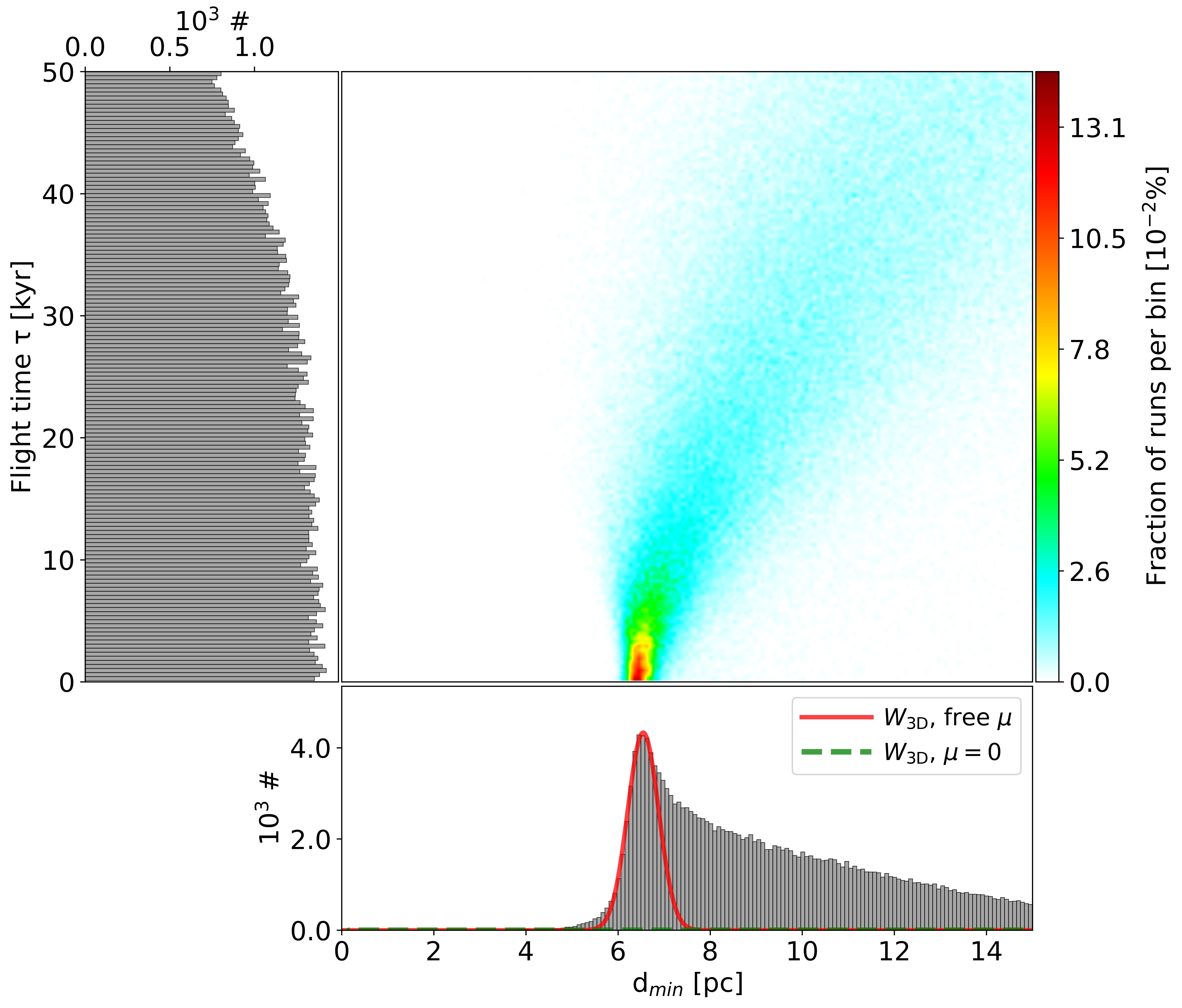}
    \caption{}
    \label{fig:NSSNRerr5}
\end{subfigure}

\caption{\textit{Top left} (Fig.~\ref{fig:NSHD}): Same as Fig.~\ref{fig:HDtheia6999}, but for the HD~254577--NS (BSS) pair with full proper motion uncertainties (see Sect.~\ref{sec:res_bss_ns}). Neither Eq.~\ref{eq:w3d} nor Eq.~\ref{eq:w3d_mu0} satisfactorily describes the $d_{\mathrm{min}}$ distribution; the free-$\mu$ solution yields $\mu = 0.026$\,pc and a large $\sigma = 3.071$\,pc. \textit{Top right} (Fig.~\ref{fig:NSHDerr5}): Same as top left, but with reduced uncertainties. The free-$\mu$ solution yields $\mu = 0.025$\,pc and a reduced $\sigma = 1.729$\,pc. \textit{Bottom left} (Fig.~\ref{fig:NSSNR}): Same as top left, but for the NS--SNR geometric center (BSS) pair with full uncertainties (see Sect.~\ref{sec:res_bss_snr}). The free-$\mu$ solution yields $\mu = 6.148$\,pc, $\sigma = 1.351$\,pc, and a most likely separation of 6.360\,pc. \textit{Bottom right} (Fig.~\ref{fig:NSSNRerr5}): Same as bottom left, but with reduced uncertainties. The free-$\mu$ solution yields $\mu = 6.530$\,pc and $\sigma = 0.238$\,pc, confirming that the NS does not trace back to the geometric center of IC~443.}
\end{figure*}
\subsubsection{HD~254577--NS pair}
\label{sec:res_bss_ns}

For the first set of 5 million Monte Carlo runs using the full NS proper-motion uncertainties of $\pm33.9$~mas~yr$^{-1}$ \citep{2015ApJ...808...84S}, neither the $\mu = 0$ limiting case of Eq.~(\ref{eq:w3d_mu0}) nor the free-$\mu$ adaptation of Eq.~(\ref{eq:w3d}) satisfactorily describes the first part of the resulting $d_{\min}$ distribution (see Fig.~\ref{fig:NSHD}). The free-$\mu$ form yields only a marginal fit with $\mu = 0.026$~pc and a large $\sigma = 3.07$~pc. Instead, the distribution is dominated by a significant concentration of runs near $d_{\min} \approx 6$~pc. Because of the large proper-motion errors, the simulation explores many non-converging trajectories, in which the NS moves parallel, anti-parallel, or predominantly radially relative to the star. Their transverse separation barely changes over time, so their minimum separation piles up at this present-day value, masking any genuine convergence signal.

Since the NS proper motion is poorly constrained, we therefore examine the close-encounter runs of this full-uncertainty simulation directly. We find 6947 runs (0.139\%) with $d_{\rm min}<1$\,pc, for which the sampled NS proper motion has a mean of $\mu_{\alpha}^{*} = -38.1 \pm 18.3$\,mas\,yr$^{-1}$ and $\mu_{\delta} = -12.8 \pm 6.2$\,mas\,yr$^{-1}$, and 78 runs (0.002\%) with $d_{\rm min}<0.1$\,pc, for which the means are $\mu_{\alpha}^{*} = -40.4 \pm 17.3$\,mas\,yr$^{-1}$ and $\mu_{\delta} = -13.5 \pm 4.7$\,mas\,yr$^{-1}$, where the uncertainties are the standard deviations. In both cases the mean proper motion lies within $0.6\sigma$ of the measurement of \citet{2015ApJ...808...84S} in each component. These values are the proper motion that the NS would need to have for a common origin with HD~254577, and can be tested with future high-precision astrometry of the NS.

To determine if a true kinematic signal exists beneath this geometric pile-up, we evaluated the second set of runs where the proper-motion uncertainties were reduced by a factor of five (as introduced in Sect.~\ref{sec:sim_bss_ns}). This reduction was chosen such that the $\pm5\sigma$ sampling range of the reduced uncertainty, $\pm33.9$\,mas\,yr$^{-1}$, corresponds to the $\pm1\sigma$ range of the original measurement, thereby confining the simulation to the region of highest probability density of the original Gaussian and maximizing sensitivity to any genuine kinematic signal. This reduction does not imply that the true uncertainties are smaller; it serves as a sensitivity test of whether the $\mu = 0$ limiting case of Eq.~(\ref{eq:w3d_mu0}) can describe the slope and peak of the $d_{\min}$ distribution when sampling is restricted in this way and holds only if the true proper motion lies within this range. In this regime, the background of non-converging runs is sufficiently suppressed, and the $d_{\min}$ distribution displays a well-defined shape with a clear primary peak at $3.453$~pc (see Fig.~\ref{fig:NSHDerr5}). The $\mu = 0$ limiting case of Eq.~(\ref{eq:w3d_mu0}) and the free-$\mu$ adaptation of Eq.~(\ref{eq:w3d}) are nearly identical and together provide a good description of almost the entire distribution, with the free-$\mu$ form yielding $\mu = 0.025$~pc and $\sigma = 1.729$~pc. A secondary bump remains visible near $d_{\min} \approx 6$~pc, the residual of the geometric pile-up, which the smaller uncertainties reduce but do not fully eliminate. The flight-time distribution shows a marginally higher concentration in the range $\approx 10$--$30$~kyr, consistent with the most likely age of IC~443 inferred by \citet{2026A&A...707A..50D}.

\subsubsection{NS--SNR geometric center pair}
\label{sec:res_bss_snr}

For the traceback of the NS against the geometric center of IC~443, the full-uncertainty run of 5 million Monte Carlo tracebacks yields a $d_{\min}$ distribution dominated by the same geometric pile-up described in Sect.~\ref{sec:res_bss_ns}, with a pronounced concentration near $d_{\min} \approx 6.36$~pc reflecting the present-day 2D separation of $\approx 6.7$~pc between the NS and the SNR geometric center (see Fig.~\ref{fig:NSSNR}). The $\mu = 0$ limiting case of Eq.~(\ref{eq:w3d_mu0}) fails to describe the distribution. 

We find 654 runs (0.013\%) with $d_{\rm min}<1$\,pc, for which the sampled NS proper motion has a mean of $\mu_{\alpha}^{*} = 3.7 \pm 3.3$\,mas\,yr$^{-1}$ and $\mu_{\delta} = -35.4 \pm 14.8$\,mas\,yr$^{-1}$ and 8 (0.0002\%) runs with a $d_{\rm min}<0.1$\,pc, for which the means are $\mu_{\alpha}^{*} = 3.8 \pm 1.4$\,mas\,yr$^{-1}$ and $\mu_{\delta} = -38.3 \pm 13.3$\,mas\,yr$^{-1}$, where the uncertainties are the standard deviations. The $\mu_{\delta}$ lies about $1\sigma$ from the measurement of \citet{2015ApJ...808...84S}.

In the full-uncertainty run, the free-$\mu$ adaptation of Eq.~(\ref{eq:w3d}) provides a marginally better description with $\mu = 6.15$~pc and $\sigma = 1.35$~pc, suggesting that a cleaner signal may emerge once the background runs are suppressed, motivating the run with reduced proper-motion uncertainties. In this run, the $d_{\min}$ distribution takes on a well-defined, smooth shape free of the artificial pile-up seen in the full-error run (see Fig.~\ref{fig:NSSNRerr5}). The free-$\mu$ adaptation of Eq.~(\ref{eq:w3d}) fits the first part of the $d_{\mathrm{min}}$ histogram well, yielding $\mu = 6.53$~pc and $\sigma = 0.24$~pc. The $\mu = 0$ solution does not describe the distribution at all. The small $\sigma$ shows that the result is tightly constrained, with the most probable closest approach between the NS and the SNR geometric center being $\approx 6.5$~pc, providing evidence against a genuine past encounter.

Comparing the two BSS traceback results, a clear and meaningful contrast emerges. In the full-uncertainty runs, $\sim10x$ more runs are found with $d_{\rm min}<0.1$\,pc for the HD~254577--NS pair than for the NS--center pair (78 versus 8 of $5\times10^{6}$ runs each), and the ratio is similar for $d_{\rm min}<1$\,pc (6947 versus 654 runs). In the reduced-error runs, the HD~254577--NS pair yields $\mu \approx 0$~pc with $\sigma = 1.73$~pc, consistent with the two objects sharing a common origin within the uncertainties and with the flight-time distribution peaking in the 10--30~kyr range compatible with the age of IC~443 suggested by \citet{2026A&A...707A..50D}. For the NS--SNR geometric center pair, the same analysis yields $\mu = 6.53$~pc, confirming that the NS does not trace back to the geometric center of the remnant. This is consistent with the east-to-west direction of the PWN cometary tail \citep{2001ApJ...554L.205O} and the kinematic analysis of \citet{2026A&A...707A..50D}. Taken together, these results support the interpretation that the SN explosion occurred at an off-centered site traced by HD~254577, rather than at the geometric center of the remnant.

\begin{figure*}
    \centering
    \includegraphics[width=0.49\textwidth]{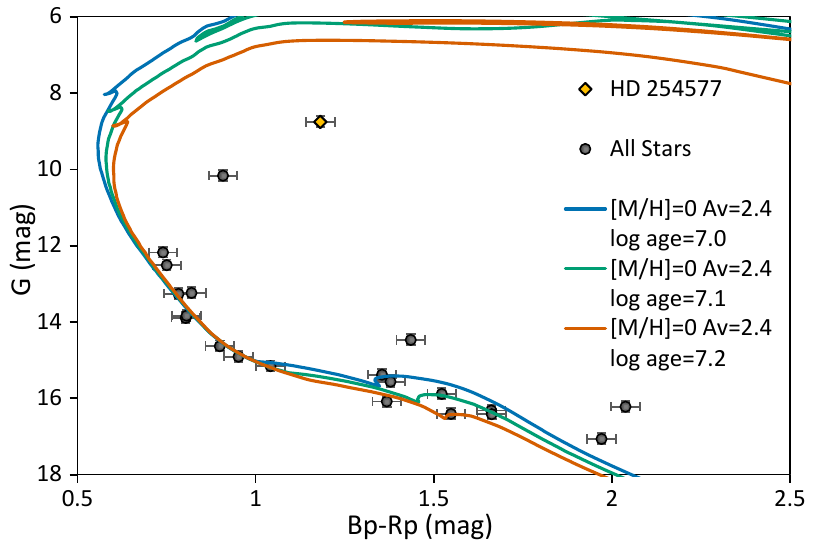}
    \includegraphics[width=0.49\textwidth,height=6.1cm]{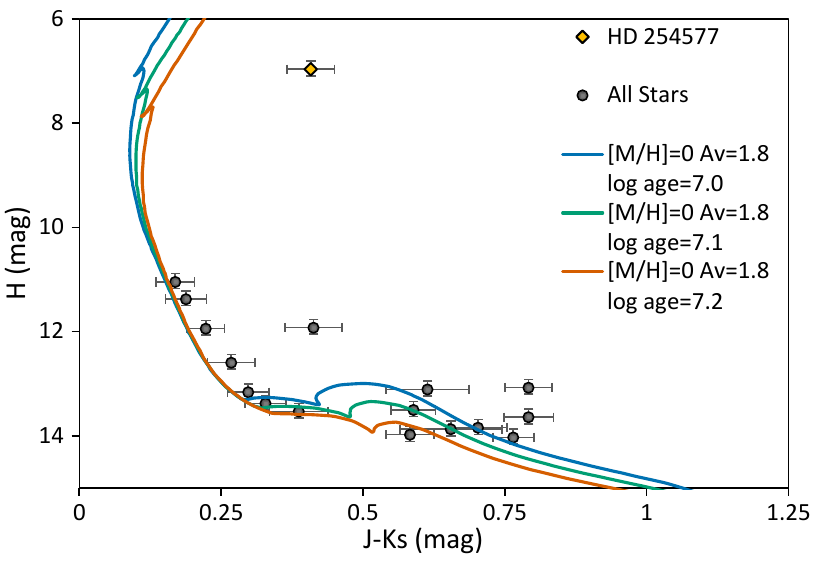}    
    \caption{Color--magnitude diagrams (CMDs) of the 20 likely members of the stellar group (grey circles), overlaid with PARSEC isochrones \citep{2012MNRAS.427..127B,2014MNRAS.444.2525C,2015MNRAS.452.1068C,2014MNRAS.445.4287T}. All isochrones assume a distance of $d = 1722$~pc. \textit{Left:} Gaia $G$ vs.\ $G_\mathrm{BP} - G_\mathrm{RP}$ CMD with three closest fitting isochrones. \textit{Right:} 2MASS $H$ vs.\ $J - K_s$ CMD with three closest fitting isochrones. The two brightest stars out of the isochrones are HD~254577 (yellow diamond) and HD~254477 (left figure only).}
    \label{fig:dincelgaia}
\end{figure*}

\subsection{Photometric analysis of the stellar group at the explosion center}
\label{sec:stellargroup}

\citet{2026A&A...707A..50D} identified a group of 85 stars within 20~arcmin of the runaway star and a more compact subgroup of 10 stars centered on HD~254477 as the most probable birth site. Using the atmospheric parameters of 17 OB-type stars in the broader group, they compared their positions in the Kiel diagram with stellar isochrones and derived a cluster age of $\log(\mathrm{age[yr]}) = 6.7\pm0.1$. Although the OB-type stars alone were compatible with a broad range of isochrone ages, HD~254577 provided the decisive constraint. Since the BSS traceback points to a specific explosion site, we searched for a stellar group directly at that location, as this is where the progenitor cluster would have been prior to the SN. We adopted the explosion site coordinates for an NS age of 20~kyr from \citet{2026A&A...707A..50D}, corresponding to the midpoint of the most plausible age range, and searched within 6~arcmin ($\sim$3 pc) of that position.

After selecting Gaia~DR3 stars within the search radius with parallax values between 0.5 and 0.65~mas, detected on a significance larger than 5, and removing outliers by the same filtering procedure as in Sect.~\ref{sec:oc0310_analysis}, we found a group of 20 stars at a mean distance of $1722^{+101}_{-122}$~pc, where the uncertainties are the mean of the 16th and 84th percentile confidence limits across all member stars. It has a mean proper motion of $ 0.410 \pm 0.10$~mas~yr$^{-1}$ and $-1.977 \pm 0.37$~mas~yr$^{-1}$ in right ascension and declination respectively, where the errors represent the standard deviations. A compact subgroup of 11 stars, also centered on HD~254477 as in \citet{2026A&A...707A..50D}, was identified within this larger group at a mean distance of $1716^{+75}_{-88}$~pc, with a mean proper motion of $0.444 \pm 0.10$~mas~yr$^{-1}$ and $-1.874 \pm 0.33$~mas~yr$^{-1}$. We constructed optical ($G$ vs.\ $G_\mathrm{BP}-G_\mathrm{RP}$) and NIR ($H$ vs.\ $J-K_s$) CMDs (Fig.~\ref{fig:dincelgaia}) for both groups and fitted theoretical isochrones following the same procedure as in Sect.~\ref{sec:oc0310_analysis}. Both CMDs yield $\log(\mathrm{age[yr]}) = 7.1 \pm 0.1$, corresponding to approximately 10--16~Myr, with $A_V = 2.4 \pm 0.1$~mag in the optical and $A_V = 1.8 \pm 0.1$~mag in the NIR, and $[\mathrm{M/H}] = 0.0 \pm 0.2$. The same age is found for the 11-star subgroup independently. Table~\ref{tab:app_explosion_group_members} lists the members of the 20-star group along with their astrometric and photometric parameters. As also noted by \citet{2026A&A...707A..50D} for their group around HD~254577, the two brightest stars, HD~254577 and HD~254477, do not follow the isochrone sequence. HD~254577 appears dimmer and displaced to redder colors relative to the \mbox{$\log(\mathrm{age[yr]})=7.1$} isochrone, likely due to differential extinction along this line of sight, while HD~254477 is a spectroscopic binary \citep{2026A&A...707A..50D} displacing it from the single-star isochrone.

Assuming the runaway star--SNR progenitor binary originated from this stellar group, we identify the progenitor as the most evolved, and thus the most massive, star at the terminal point of each isochrone. The progenitor is found to have a ZAMS mass of $13.6$--$19.3~\rm{M}_{\odot}$.

\subsection{Pre-SN binary interaction scenario}
\label{sec:binaryhistory}

\begin{table}
\caption{Calculated parameters of the pre-SN binary for the peculiar
velocity of 31\,km\,s$^{-1}$.}
\label{tab:presn_binary}
\centering
\renewcommand{\arraystretch}{1.1}
\setlength{\tabcolsep}{10pt}
\begin{tabular}{lcccc}
\hline\hline
$M_{\mathrm{run}}~\&~M_{\mathrm{pro}}$ &
$a$ &
$P$ &
$v_{\mathrm{orb}}$ &
$R_{\mathrm{L}}$ \\
$~~~(\rm{M}_{\odot})$ & $(\rm{R}_{\odot})$ & (days) & (km\,s$^{-1}$) & $(\rm{R}_{\odot})$ \\
\hline
6.0 \& 19 &    	 2867 &	3555    &	9.79    &	1378  \\
6.0 \& 15 &    	 2127 &	2479    &	12.40   &	978   \\
6.0 \& 10 &    	 1241 &	1266    &	18.60   &	526   \\
6.0 \& 5 &     	  451 &	335     &	37.20   &	164   \\
8.1 \& 19 &  	 2644 &	3026    &	13.22   &	1201  \\
8.1 \& 15 &  	 1934 &	2049    &	16.74   &	838   \\
8.1 \& 10 &  	 1097 &	989     &	25.11   &	436   \\
8.1 \& 5 &   	 379  &	236     &	50.22   &	128   \\
10.7 \& 19 & 	2413  &	2519    &	17.46   &	1036  \\
10.7 \& 15 & 	1738  &	1655    &	22.11   &	710   \\
10.7 \& 10 & 	959   &	756     &	33.17   &	358   \\
10.7 \& 5 &  	316   &	164     &	66.34   &	100   \\
14.4 \& 19 & 	2146  &	1992    &	23.49   &	865   \\
14.4 \& 15 & 	1519  &	1265    &	29.76   &	581   \\
14.4 \& 10 & 	814   &	544     &	44.64   &	283   \\
14.4 \& 5 &  	256   &	108     &	89.28   &	75    \\
\hline
\end{tabular}
\tablefoot{ 
The first column lists the assumed configuration of present-day masses of the runaway star and the pre-SN mass of the progenitor, respectively. The binary separation, the period, the orbital velocity of the progenitor, and the Roche-lobe radius for different 
configurations are provided, respectively and their uncertainties are within 10\%.
}
\end{table}

With the progenitor ZAMS mass established above, we attempted to place an independent constraint on the present-day mass of HD~254577 through multi-band photometry (optical and NIR). We therefore determined the total line-of-sight extinction by applying the relation

\begin{equation}
A_V = \frac{(m_{\lambda_1} - m_{\lambda_2})_\mathrm{obs} - (m_{\lambda_1} - m_{\lambda_2})_\mathrm{theo}}{(A_{\lambda_1}/A_V) - (A_{\lambda_2}/A_V)},
\label{eq:av}
\end{equation}

where $(m_{\lambda_1} - m_{\lambda_2})_\mathrm{theo}$ is the theoretical color for $T_\mathrm{eff} = 24\,000$\,K and $\log(g\,\rm{[cm\,s^{-2}]}) = 2.75$ \citep{2026A&A...707A..50D}, and $A_{\lambda}/A_V$ are the extinction ratios from \citet{1989ApJ...345..245C}, to ten independent photometric color combinations. Colors involving the broad $G$ band were excluded owing to their inconsistent $A_V$ estimates; the remaining ten color combinations from $G_{\rm BP}$, $G_{\rm RP}$, $J$, $H$, and $K_s$ were used, yielding mutually consistent estimates of $A_V = 3.51 \pm 0.09$\,mag. Applying this correction and adopting $r_\mathrm{geo} = 1701^{+55}_{-54}$\,pc, we derived the bolometric luminosity via band-averaged bolometric corrections \citep{2020MNRAS.495.2738P, 2010AJ....140.1158T, 1996ApJ...469..355F}, the stellar radius from $L = 4\pi R^2 \sigma T_\mathrm{eff}^4$, and the mass from $M = gR^2/G$. This yields $6.0$--$8.1\,\rm{M}_{\odot}$ for $\log(g\,\rm{[cm\,s^{-2}]}) = 2.75$ and $10.7$--$14.4\,\rm{M}_{\odot}$ for $\log(g\,\rm{[cm\,s^{-2}]}) = 3.0$. These values are substantially lower than the mass of $26$--$41\,\rm{M}_{\odot}$ proposed by \citet{2026A&A...707A..50D}, which assumed the star to have evolved as a single star in thermal equilibrium. Similarly, the apparent age of $4$--$6$\,Myr derived by them is noticeably younger than the \mbox{10--16\,Myr} age of the surrounding stellar population found in this work.

A possible explanation for this discrepancy is that HD~254577 was rejuvenated through a common-envelope (CE) phase prior to the SN. Given that the progenitor ZAMS mass of $13.6$--$19.3$\,M$_\odot$ is only moderately larger than the current mass of HD~254577 ($6.0$--$14.4$\,M$_\odot$), the two components were likely of comparable initial mass. As both stars evolved off the main sequence on similar timescales, the system may have entered a contact configuration in which both components filled their Roche lobes in quick succession, leading to the formation of a CE \citep{1976IAUS...73...75P,2013A&ARv..21...59I}. Mass and energy exchange during this phase would have rejuvenated the secondary, rendering its apparent age younger than the surrounding stellar population. The subsequent core collapse of the primary disrupted the binary via the BSS \citep{1961BAN....15..265B}, while the SN ejecta may have partially stripped the outer envelope of HD~254577.

To characterize the range of pre-SN binary configurations consistent with these mass estimates, we computed the orbital separation $a$, period $P$, progenitor orbital velocity $v_\mathrm{orb}$, and Roche-lobe radius $R_\mathrm{L}$ for each combination of runaway and progenitor mass, adopting the peculiar velocity of HD~254577 of $31\,\mathrm{km\,s}^{-1}$ \citep{2026A&A...707A..50D} and the Roche-lobe formulation of \citet{1983ApJ...268..368E} (Table~\ref{tab:presn_binary}). In the CE scenario described above, the progenitor is expected to have lost its hydrogen envelope during the CE interaction, leaving a naked helium core at the time of the SN. For a ZAMS mass of $13.6$--$19.3\,\rm{M}_{\odot}$, the resulting helium core mass is expected to be of order $\sim$5\,$\rm{M}_{\odot}$ \citep{1976IAUS...73...35V,2000ARA&A..38..113T,2017ApJ...842..125Z}, making the $M_\mathrm{pro} = 5\,\rm{M}_{\odot}$ configurations in Table~\ref{tab:presn_binary} a possible representative of the immediate pre-SN state. It should be noted that, with the exception of the $(M_\mathrm{run}, M_\mathrm{pro}) = (6, 19)\,\rm{M}_{\odot}$ and $(8, 19)\,\rm{M}_{\odot}$ configurations, whose Roche-lobe radii exceed $\sim$$1\,000\,\rm{R}_{\odot}$, the primary Roche lobe is expected to be filled in all remaining cases listed in Table~\ref{tab:presn_binary}.

\section{Summary}

We systematically test the DES and the BSS for the runaway star HD~254577 and examine the likelihood of a binary SN origin shared with the NS CXOU~J061705.3+222127. Monte Carlo orbit traceback simulations of HD~254577 identified no viable DES parent cluster among the 60 currently cataloged candidates in the search volume: the only close encounter (OC~0310, $<4$\,pc) involves a cluster too old ($\log(\mathrm{age[yr]}) = 7.2 \pm 0.1$) for an ejection via the DES.

Monte Carlo traceback simulations of the runaway--NS pair, using the full NS proper-motion uncertainties, show that close encounters are rare but present: 78 of $5\times10^{6}$ runs (0.002\%) reach $d_{\min}<0.1$\,pc, about ten times more than for the NS--geometric center pair (8 runs). The sampled NS proper motions in these close-encounter runs ($\mu_{\alpha}^{*} \approx -40$\,mas\,yr$^{-1}$ and $\mu_{\delta} \approx -13$\,mas\,yr$^{-1}$) lie within $0.6\sigma$ of the measured values, and suggest the proper motion the NS would need to have for a common origin with HD~254577. As a sensitivity test, when the proper-motion uncertainties are reduced to probe the region of highest probability density, the $d_{\min}$ distribution is well described by the $\mu = 0$ limiting case, with a free-$\mu$ adaptation yielding $\mu = 0.03$~pc and $\sigma = 1.73$~pc. This is consistent with both objects having shared a common spatial origin within the uncertainties, with a flight time of 10--30~kyr. In contrast, the traceback of the NS against the geometric center of the remnant yields $\mu = 6.53$~pc with a tightly constrained $\sigma = 0.24$~pc in the reduced-error run, providing evidence against an origin at the geometric center of IC~443. Taken together, these results support the interpretation that the NS and HD~254577 share a common binary origin at an off-centered explosion site.

A stellar group of 20 stars identified at the explosion site proposed by \citet{2026A&A...707A..50D} yields an age of $\log(\mathrm{age[yr]})\,=\,7.1 \pm 0.1$ ($10$--$16$\,Myr) from isochrone fitting to both Gaia and 2MASS CMDs, older than the apparent age of $4$--$6$\,Myr previously found. Independent multi-band photometry yields a present-day mass of $6.0$--$14.4\,\rm{M}_{\odot}$ for HD~254577, substantially lower than the $26$--$41\,\rm{M}_{\odot}$ inferred from Kiel diagram fitting. Both discrepancies can likely be explained with a prior CE phase in which the two components, of comparable initial mass, filled their Roche lobes in quick succession, driving mass exchange that rejuvenated the apparent age of HD~254577 and reduced its effective mass. The progenitor is inferred to have had a ZAMS mass of $13.6$--$19.3\,\rm{M}_{\odot}$.

Overall, these results strongly suggest a BSS origin for HD~254577, while DES appears unlikely.
On the other hand, \citet{2026NatCo..17.6190M} proposed that the progenitors of SNR~G189.6+03.3 and IC~443 might have been members of the same binary system. For both scenarios to be reconciled, a multiple massive-star system would be required, in which the most massive star exploded first to form SNR~G189.6+03.3, ejecting a binary that subsequently moved away before the second SN produced IC~443. The plausibility of such a scenario remains to be investigated.

\begin{acknowledgements}
We thank Frank Gie{\ss}ler for his contribution, namely the traceback code used in this work. We thank Valeri V. Hambaryan for valuable discussions on the statistical analysis of the traceback simulations. This work is based on observations obtained with telescopes of the University Observatory Jena, operated by the Astrophysical Institute of the Friedrich-Schiller-University Jena. This research has made use of the VizieR catalog access tool, CDS, Strasbourg, France \citep{10.26093/cds/vizier}. The original description of the VizieR service was published in \citet{vizier2000}. This research has made use of the "Aladin sky atlas" developed at CDS, Strasbourg Observatory, France. The Digitized Sky Survey was produced at the Space Telescope Science Institute under U.S. Government grant NAG W-2166. The images of these surveys are based on photographic data obtained using the Oschin Schmidt Telescope on Palomar Mountain and the UK Schmidt Telescope. The plates were processed into the present compressed digital form with the permission of these institutions. This publication makes use of data products from the Two Micron All Sky Survey, which is a joint project of the University of Massachusetts and the Infrared Processing and Analysis Center/California Institute of Technology, funded by the National Aeronautics and Space Administration and the National Science Foundation. This work has made use of data from the European Space Agency (ESA) mission {\it Gaia} (\url{https://www.cosmos.esa.int/gaia}), processed by the {\it Gaia} Data Processing and Analysis Consortium (DPAC, \url{https://www.cosmos.esa.int/web/gaia/dpac/consortium}). Funding for the DPAC has been provided by national institutions, in particular the institutions
participating in the {\it Gaia} Multilateral Agreement.
\end{acknowledgements}

\bibliographystyle{bibtex/aa_withlinks}
\bibliography{bibtex/name}

\appendix
\onecolumn
\section{Candidate clusters for the DES traceback simulations of HD~254577}
\setlength{\LTcapwidth}{\linewidth}
\small
\setlength{\tabcolsep}{5pt}
\begin{longtable}{@{}l c c c c c c c c@{}}
\caption{\label{tab:app_clusters}Candidate open clusters searched in the Monte Carlo traceback simulations for HD~254577, ordered by angular separation $r$ from the runaway star. Proper motions, parallaxes, and radial velocities are listed with their quoted uncertainties which are the standard deviations.}\\
\toprule
Cluster & $r$ & RA (J2000) & Dec. (J2000) & $\mu_{\alpha}^{*}$ & $\mu_{\delta}$ & $\varpi$ & RV & Catalog \\
 & (deg) & ([hh mm ss]) & ([dd mm ss]) & (mas\,yr$^{-1}$) & (mas\,yr$^{-1}$) & (mas) & (km\,s$^{-1}$) & \\
\midrule
\endfirsthead
\caption{Continued.}\\
\toprule
Cluster & $r$ & RA (J2000) & Dec. (J2000) & $\mu_{\alpha}^{*}$ & $\mu_{\delta}$ & $\varpi$ & RV & Catalog \\
 & (deg) & ([hh mm ss]) & ([dd mm ss]) & (mas\,yr$^{-1}$) & (mas\,yr$^{-1}$) & (mas) & (km\,s$^{-1}$) & \\
\midrule
\endhead
\bottomrule
\endfoot
\bottomrule
\endlastfoot

    HSC 1502 & 0.223 & 06 17 53.64 & +22 37 55.17 & $0.433 \pm 0.0088$ & $-1.676 \pm 0.0098$ & $0.5268 \pm 0.010872$ & $20.7 \pm 15.0$\tablefootmark{(a)} & Hunt \\[3pt]
    OC 0315 & 0.517 & 06 19 44.61 & +22 06 53.08 & $0.624 \pm 0.0213$ & $-2.502 \pm 0.0225$ & $0.5472 \pm 0.020497$ & $20.7 \pm 15.0$\tablefootmark{(a)} & Hunt \\[3pt]
    UBC 1305 & 0.528 & 06 15 45.45 & +22 35 17.07 & $-0.358 \pm 0.0118$ & $-1.660 \pm 0.0172$ & $0.5189 \pm 0.035907$ & $20.7 \pm 15.0$\tablefootmark{(a)} & Hunt \\[3pt]
    OC 0310 & 0.616 & 06 15 18.73 & +22 16 03.91 & $0.280 \pm 0.0135$ & $-1.825 \pm 0.0218$ & $0.5328 \pm 0.023231$ & $20.7 \pm 15.0$\tablefootmark{(a)} & Hunt \\[3pt]
    OC 0316 & 0.768 & 06 21 03.62 & +22 10 14.34 & $0.246 \pm 0.0132$ & $-2.349 \pm 0.0143$ & $0.5422 \pm 0.031682$ & $20.7 \pm 15.0$\tablefootmark{(a)} & Hunt \\[3pt]
    Collinder 89 & 0.788 & 06 18 48.56 & +23 10 10.64 & $0.453 \pm 0.0099$ & $-1.556 \pm 0.0171$ & $0.5136 \pm 0.014082$ & $20.7 \pm 15.0$\tablefootmark{(a)} & Hunt \\[3pt]
    OC 0312 & 1.300 & 06 23 03.51 & +22 56 10.75 & $0.377 \pm 0.0220$ & $-2.455 \pm 0.0271$ & $0.5855 \pm 0.020645$ & $20.7 \pm 15.0$\tablefootmark{(a)} & Hunt \\[3pt]
    FSR 0902 & 1.849 & 06 18 18.63 & +20 33 43.74 & $0.443 \pm 0.0162$ & $-2.625 \pm 0.0162$ & $0.5131 \pm 0.03091$ & $20.7 \pm 15.0$\tablefootmark{(a)} & Hunt \\[3pt]
    CWNU 39 & 1.899 & 06 10 57.65 & +23 26 02.41 & $-0.317 \pm 0.0117$ & $-1.763 \pm 0.0121$ & $0.5102 \pm 0.035042$ & $20.7 \pm 15.0$\tablefootmark{(a)} & Hunt \\[3pt]
    CWNU 1355 & 1.970 & 06 24 14.21 & +21 05 53.41 & $-0.778 \pm 0.0280$ & $-4.074 \pm 0.0153$ & $0.6072 \pm 0.05544$ & $20.7 \pm 15.0$\tablefootmark{(a)} & Hunt \\[3pt]
    Theia 3475 & 2.069 & 06 12 47.60 & +24 06 44.81 & $0.146 \pm 0.0096$ & $-1.996 \pm 0.0111$ & $0.5156 \pm 0.026285$ & $20.7 \pm 15.0$\tablefootmark{(a)} & Hunt \\[3pt]
    UBC 1303 & 2.353 & 06 07 58.32 & +21 54 52.64 & $0.890 \pm 0.0164$ & $-3.511 \pm 0.0243$ & $0.5036 \pm 0.031937$ & $20.7 \pm 15.0$\tablefootmark{(a)} & Hunt \\[3pt]
    Pismis 27 & 2.419 & 06 10 54.26 & +20 37 12.28 & $-0.237 \pm 0.0272$ & $-2.097 \pm 0.0146$ & $0.5116 \pm 0.02516$ & $20.7 \pm 15.0$\tablefootmark{(a)} & Hunt \\[3pt]
    NGC 2175 & 2.657 & 06 09 23.79 & +20 38 08.50 & $0.386 \pm 0.0318$ & $-2.246 \pm 0.0205$ & $0.5116 \pm 0.040432$ & $20.7 \pm 15.0$\tablefootmark{(a)} & Hunt \\[3pt]
    CWNU 2157 & 2.752 & 06 07 39.87 & +21 01 29.18 & $1.447 \pm 0.0199$ & $-2.418 \pm 0.0286$ & $0.5494 \pm 0.02235$ & $20.7 \pm 15.0$\tablefootmark{(a)} & Hunt \\[3pt]
    Dutra Bica 84 & 3.166 & 06 09 31.92 & +24 55 44.40 & $-0.116 \pm 0.1920$ & $-2.215 \pm 0.2520$ & $0.5000 \pm 0.0270$ & $20.7 \pm 15.0$\tablefootmark{(a)} & Hao \\[3pt]
    FSR 0909 & 3.440 & 06 15 42.72 & +19 00 28.80 & $0.414 \pm 0.1230$ & $-1.925 \pm 0.2430$ & $0.5400 \pm 0.0360$ & $20.7 \pm 15.0$\tablefootmark{(a)} & Hao \\[3pt]
    OC 0321 & 3.548 & 06 22 10.82 & +19 00 15.41 & $-0.709 \pm 0.0162$ & $0.285 \pm 0.0084$ & $0.5042 \pm 0.035986$ & $20.7 \pm 15.0$\tablefootmark{(a)} & Hunt \\[3pt]
    FSR 0905 & 3.658 & 06 33 43.43 & +22 18 47.13 & $1.851 \pm 0.0105$ & $-3.805 \pm 0.0100$ & $0.6444 \pm 0.064806$ & $2.2 \pm 3.37$ & Hunt \\[3pt]
    Skiff J0619+18.5 & 3.890 & 06 19 19.54 & +18 32 01.83 & $-0.559 \pm 0.0102$ & $-1.339 \pm 0.0120$ & $0.6228 \pm 0.048443$ & $20.7 \pm 15.0$\tablefootmark{(a)} & Hunt \\[3pt]
    FSR 0906 & 4.319 & 06 07 42.24 & +18 48 32.40 & $0.244 \pm 0.1880$ & $-0.889 \pm 0.2610$ & $0.5580 \pm 0.0430$ & $20.7 \pm 15.0$\tablefootmark{(a)} & Hao \\[3pt]
    CWNU 1451 & 4.512 & 06 00 16.13 & +24 24 20.75 & $1.920 \pm 0.0126$ & $-2.794 \pm 0.0137$ & $0.5200 \pm 0.039527$ & $20.7 \pm 15.0$\tablefootmark{(a)} & Hunt \\[3pt]
    Basel 11B & 4.582 & 05 58 12.02 & +21 58 25.11 & $0.024 \pm 0.0112$ & $-4.132 \pm 0.0107$ & $0.5635 \pm 0.06887$ & $3.8 \pm 1.77$ & Hunt \\[3pt]
    Theia 6999 & 5.001 & 05 58 37.60 & +20 12 21.42 & $0.950 \pm 0.0279$ & $-2.542 \pm 0.0114$ & $0.5301 \pm 0.033825$ & $27.9 \pm 18.51$ & Hunt \\[3pt]
    HSC 1455 & 5.195 & 06 09 02.05 & +27 11 54.93 & $-1.194 \pm 0.0171$ & $-4.719 \pm 0.0258$ & $0.6533 \pm 0.038499$ & $20.7 \pm 15.0$\tablefootmark{(a)} & Hunt \\[3pt]
    LP 2143 & 5.281 & 06 03 56.45 & +26 37 46.02 & $0.309 \pm 0.0087$ & $-0.025 \pm 0.0081$ & $0.5283 \pm 0.048377$ & $32.1 \pm 1.56$ & Hunt \\[3pt]
    NGC 2248 & 5.448 & 06 34 38.64 & +26 18 10.80 & $-0.592 \pm 0.3630$ & $-2.514 \pm 0.3390$ & $0.5250 \pm 0.0300$ & $20.7 \pm 15.0$\tablefootmark{(a)} & Hao \\[3pt]
    COIN-Gaia 41 & 5.533 & 05 59 18.58 & +18 59 14.98 & $-0.291 \pm 0.0154$ & $-3.688 \pm 0.0142$ & $0.5385 \pm 0.070203$ & $12.5 \pm 7.57$ & Hunt \\[3pt]
    FSR 0923 & 5.702 & 06 10 35.39 & +16 58 25.15 & $0.513 \pm 0.0110$ & $0.151 \pm 0.0157$ & $0.5684 \pm 0.072677$ & $20.7 \pm 15.0$\tablefootmark{(a)} & Hunt \\[3pt]
    FSR 0924 & 5.843 & 06 10 19.92 & +16 50 42.00 & $0.238 \pm 0.2210$ & $-0.227 \pm 0.2320$ & $0.5070 \pm 0.0400$ & $20.7 \pm 15.0$\tablefootmark{(a)} & Hao \\[3pt]
    OC 0302 & 5.919 & 05 54 50.79 & +25 05 35.89 & $0.808 \pm 0.0151$ & $-3.852 \pm 0.0133$ & $0.5148 \pm 0.042901$ & $20.7 \pm 15.0$\tablefootmark{(a)} & Hunt \\[3pt]
    HSC 1445 & 6.103 & 06 01 18.04 & +27 12 41.83 & $-0.243 \pm 0.0098$ & $-2.298 \pm 0.0110$ & $0.5104 \pm 0.034024$ & $20.7 \pm 15.0$\tablefootmark{(a)} & Hunt \\[3pt]
    HSC 1538 & 6.336 & 06 12 04.25 & +16 13 25.98 & $0.012 \pm 0.0187$ & $-3.039 \pm 0.0199$ & $0.5133 \pm 0.037075$ & $20.7 \pm 15.0$\tablefootmark{(a)} & Hunt \\[3pt]
    BDSB 77 & 6.535 & 05 50 12.24 & +23 52 48.00 & $0.515 \pm 0.2350$ & $-2.101 \pm 0.3060$ & $0.6640 \pm 0.0380$ & $20.7 \pm 15.0$\tablefootmark{(a)} & Hao \\[3pt]
    FSR 0931 & 6.551 & 06 13 30.90 & +15 56 25.69 & $-0.504 \pm 0.0088$ & $-0.978 \pm 0.0077$ & $0.5799 \pm 0.050961$ & $20.7 \pm 15.0$\tablefootmark{(a)} & Hunt \\[3pt]
    Theia 2231 & 6.580 & 06 00 32.36 & +27 41 08.37 & $0.177 \pm 0.0225$ & $-2.097 \pm 0.0184$ & $0.5863 \pm 0.021299$ & $20.7 \pm 15.0$\tablefootmark{(a)} & Hunt \\[3pt]
    HSC 1492 & 6.934 & 06 41 42.89 & +26 44 44.03 & $-0.196 \pm 0.0206$ & $-3.121 \pm 0.0198$ & $0.6840 \pm 0.045122$ & $24.4 \pm 4.74$ & Hunt \\[3pt]
    HSC 1440 & 7.128 & 05 56 34.22 & +27 39 04.54 & $0.131 \pm 0.0132$ & $-2.294 \pm 0.0115$ & $0.6467 \pm 0.028932$ & $20.7 \pm 15.0$\tablefootmark{(a)} & Hunt \\[3pt]
    UBC 77 & 7.354 & 05 56 44.60 & +16 59 48.48 & $0.338 \pm 0.0154$ & $-1.202 \pm 0.0197$ & $0.5764 \pm 0.048067$ & $20.7 \pm 15.0$\tablefootmark{(a)} & Hunt \\[3pt]
    UBC 76 & 7.354 & 05 55 32.89 & +17 15 52.75 & $0.144 \pm 0.0156$ & $-1.147 \pm 0.0153$ & $0.5566 \pm 0.052636$ & $20.7 \pm 15.0$\tablefootmark{(a)} & Hunt \\[3pt]
    Majaess 68 & 7.406 & 05 52 15.12 & +26 59 02.40 & $0.557 \pm 0.0750$ & $-3.080 \pm 0.1580$ & $0.6260 \pm 0.0330$ & $20.7 \pm 15.0$\tablefootmark{(a)} & Hao \\[3pt]
    Theia 2335 & 7.410 & 06 18 46.63 & +29 48 58.44 & $-0.147 \pm 0.0300$ & $-3.547 \pm 0.0224$ & $0.6624 \pm 0.033289$ & $20.7 \pm 15.0$\tablefootmark{(a)} & Hunt \\[3pt]
    Majaess 69 & 7.456 & 05 58 14.64 & +16 33 57.60 & $0.689 \pm 0.0770$ & $-1.180 \pm 0.1110$ & $0.5190 \pm 0.0370$ & $20.7 \pm 15.0$\tablefootmark{(a)} & Hao \\[3pt]
    FSR 0844 & 7.596 & 06 07 40.08 & +29 38 56.40 & $0.514 \pm 0.2060$ & $-1.881 \pm 0.2130$ & $0.5720 \pm 0.0330$ & $20.7 \pm 15.0$\tablefootmark{(a)} & Hao \\[3pt]
    Dutra-Bica 83 & 7.707 & 05 52 06.00 & +27 25 44.40 & $0.539 \pm 0.3600$ & $-1.755 \pm 0.4590$ & $0.6860 \pm 0.0630$ & $20.7 \pm 15.0$\tablefootmark{(a)} & Hao \\[3pt]
    FSR 0846 & 7.725 & 05 48 43.68 & +26 21 21.60 & $0.156 \pm 0.1930$ & $-2.040 \pm 0.2800$ & $0.5600 \pm 0.0380$ & $20.7 \pm 15.0$\tablefootmark{(a)} & Hao \\[3pt]
    OC 0300 & 7.786 & 05 45 31.87 & +24 47 03.88 & $-0.068 \pm 0.0207$ & $-2.121 \pm 0.0266$ & $0.6044 \pm 0.038111$ & $20.7 \pm 15.0$\tablefootmark{(a)} & Hunt \\[3pt]
    FSR 0951 & 7.817 & 06 22 10.46 & +14 39 27.52 & $0.226 \pm 0.0069$ & $0.013 \pm 0.0068$ & $0.5616 \pm 0.038238$ & $42.1 \pm 2.44$ & Hunt \\[3pt]
    CWNU 2105 & 7.955 & 05 49 24.62 & +27 02 28.21 & $0.156 \pm 0.0229$ & $-2.468 \pm 0.0248$ & $0.6422 \pm 0.025329$ & $20.7 \pm 15.0$\tablefootmark{(a)} & Hunt \\[3pt]
    FSR 0955 & 8.007 & 06 23 47.52 & +14 31 30.00 & $-0.224 \pm 0.2390$ & $-1.380 \pm 0.2960$ & $0.5220 \pm 0.0300$ & $20.7 \pm 15.0$\tablefootmark{(a)} & Hao \\[3pt]
    Ivanov 2 & 8.152 & 06 15 50.16 & +14 16 19.20 & $0.408 \pm 0.2510$ & $-1.177 \pm 0.5190$ & $0.6460 \pm 0.0220$ & $20.7 \pm 15.0$\tablefootmark{(a)} & Hao \\[3pt]
    FSR 0933 & 8.353 & 06 05 28.56 & +14 35 31.20 & $0.074 \pm 0.1920$ & $-1.159 \pm 0.3110$ & $0.6050 \pm 0.0440$ & $20.7 \pm 15.0$\tablefootmark{(a)} & Hao \\[3pt]
    CWNU 299 & 8.446 & 05 58 01.11 & +29 34 44.03 & $0.179 \pm 0.0157$ & $-1.991 \pm 0.0193$ & $0.5992 \pm 0.035859$ & $20.7 \pm 15.0$\tablefootmark{(a)} & Hunt \\[3pt]
    UBC 1295 & 8.742 & 05 44 52.10 & +26 53 47.28 & $0.705 \pm 0.0142$ & $-3.385 \pm 0.0158$ & $0.5353 \pm 0.063096$ & $20.7 \pm 15.0$\tablefootmark{(a)} & Hunt \\[3pt]
    FSR 0874 & 8.808 & 05 41 08.45 & +20 19 24.10 & $-0.119 \pm 0.0271$ & $-1.439 \pm 0.0260$ & $0.6518 \pm 0.033379$ & $20.7 \pm 15.0$\tablefootmark{(a)} & Hunt \\[3pt]
    FSR 0827 & 9.683 & 06 04 17.89 & +31 36 25.85 & $-0.758 \pm 0.0092$ & $-3.288 \pm 0.0085$ & $0.5014 \pm 0.067236$ & $20.7 \pm 15.0$\tablefootmark{(a)} & Hunt \\[3pt]
    UBC70 & 9.687 & 06 04 13.68 & +31 36 21.70 & $-0.756 \pm 0.0150$ & $-3.283 \pm 0.0140$ & $0.5140 \pm 0.0280$ & $20.7 \pm 15.0$\tablefootmark{(a)} & Hao \\[3pt]
    CWNU 1379 & 9.796 & 05 36 24.59 & +24 47 08.81 & $-0.772 \pm 0.0193$ & $-3.549 \pm 0.0209$ & $0.6766 \pm 0.040033$ & $20.7 \pm 15.0$\tablefootmark{(a)} & Hunt \\[3pt]
    HSC 1421 & 9.913 & 05 40 14.19 & +27 27 15.15 & $1.051 \pm 0.0181$ & $-2.084 \pm 0.0213$ & $0.6182 \pm 0.032046$ & $20.7 \pm 15.0$\tablefootmark{(a)} & Hunt \\[3pt]
    HSC 1567 & 9.950 & 06 13 53.28 & +12 30 18.76 & $-0.674 \pm 0.0263$ & $-2.417 \pm 0.0202$ & $0.6215 \pm 0.024607$ & $20.7 \pm 15.0$\tablefootmark{(a)} & Hunt \\[3pt]

    \end{longtable}
\tablefoot{
\tablefoottext{a}{No reliable cluster radial velocity was adopted from the catalog for this open cluster; the representative mean of $20.7 \pm 15.0$\,km\,s$^{-1}$ was used in the simulations.}
Hunt: \citet{2024A&A...686A..42H}; Hao: \citet{2021A&A...652A.102H}.
}

\section{OC~0310 cluster members within 10 arcmin}
\setlength{\LTcapwidth}{\linewidth}
\small
\setlength{\tabcolsep}{7pt}
\begin{longtable}{@{}l c c c c c c c c@{}}
\caption{\label{tab:app_OC0310_members}The 53 likely member stars of open cluster OC~0310, ordered by increasing $G$ magnitude (i.e. from brightest to faintest), with the parameters used to determine cluster parameters. The two brightest stars correspond to LR~Gem and BD+22~1244. Parallaxes, proper motions and photometry are from \citet{2016A&A...595A...1G,2023A&A...674A...1G} and geometric distance from \citet{2021AJ....161..147B}.}\\
\toprule
Gaia DR3 \texttt{source\_id} & $\varpi$ & $\mu_{\alpha}^{*}$ & $\mu_{\delta}$ & $G$ & $G_{\rm BP}-G_{\rm RP}$ & $r_{\rm geo}$ \\
 & (mas) & (mas\,yr$^{-1}$) & (mas\,yr$^{-1}$) & (mag) & (mag) & (pc) \\
\midrule
\endfirsthead
\caption{Continued.}\\
\toprule
Gaia DR3 \texttt{source\_id} & $\varpi$ & $\mu_{\alpha}^{*}$ & $\mu_{\delta}$ & $G$ & $G_{\rm BP}-G_{\rm RP}$ & $r_{\rm geo}$ \\
 & (mas) & (mas\,yr$^{-1}$) & (mas\,yr$^{-1}$) & (mag) & (mag) & (pc) \\
\midrule
\endhead
\bottomrule
\endfoot
\bottomrule
\endlastfoot
    {\texttt{3376972019928132608}} & $0.5485 \pm 0.0233$ & $0.152 \pm 0.027$ & $-1.657 \pm 0.024$ & $8.6848 \pm 0.0030$ & $0.5080 \pm 0.0071$ & $1735^{+66}_{-74}$ \\[3pt]
    {\texttt{3376925084525521408}} & $0.5278 \pm 0.0231$ & $0.273 \pm 0.029$ & $-1.738 \pm 0.021$ & $10.1915 \pm 0.0028$ & $0.5748 \pm 0.0048$ & $1790^{+90}_{-55}$ \\[3pt]
    {\texttt{3376922571965988864}} & $0.5629 \pm 0.0183$ & $0.248 \pm 0.020$ & $-1.941 \pm 0.015$ & $11.9963 \pm 0.0028$ & $0.5821 \pm 0.0048$ & $1644^{+40}_{-41}$ \\[3pt]
    {\texttt{3376924775287882752}} & $0.5596 \pm 0.0168$ & $0.218 \pm 0.019$ & $-1.885 \pm 0.015$ & $13.4280 \pm 0.0028$ & $0.8465 \pm 0.0050$ & $1665^{+53}_{-43}$ \\[3pt]
    {\texttt{3376924706568404480}} & $0.5513 \pm 0.0199$ & $0.291 \pm 0.024$ & $-1.895 \pm 0.019$ & $13.5304 \pm 0.0028$ & $0.8599 \pm 0.0052$ & $1683^{+56}_{-46}$ \\[3pt]
    {\texttt{3376924053733358592}} & $0.5260 \pm 0.0220$ & $0.349 \pm 0.025$ & $-1.940 \pm 0.019$ & $13.8973 \pm 0.0028$ & $0.9056 \pm 0.0049$ & $1761^{+68}_{-67}$ \\[3pt]
    {\texttt{3376972191726422528}} & $0.5243 \pm 0.0217$ & $0.308 \pm 0.023$ & $-1.920 \pm 0.019$ & $14.2185 \pm 0.0028$ & $0.8215 \pm 0.0051$ & $1757^{+87}_{-55}$ \\[3pt]
    {\texttt{3377019986122863616}} & $0.5076 \pm 0.0230$ & $0.861 \pm 0.031$ & $-2.031 \pm 0.023$ & $14.5242 \pm 0.0028$ & $0.9937 \pm 0.0054$ & $1820^{+79}_{-67}$ \\[3pt]
    {\texttt{3376971676330366464}} & $0.4932 \pm 0.0285$ & $0.194 \pm 0.029$ & $-2.342 \pm 0.022$ & $14.6052 \pm 0.0028$ & $1.0698 \pm 0.0051$ & $1888^{+91}_{-86}$ \\[3pt]
    {\texttt{3376924844007685120}} & $0.5016 \pm 0.0270$ & $0.232 \pm 0.031$ & $-1.863 \pm 0.024$ & $14.6394 \pm 0.0028$ & $0.9915 \pm 0.0058$ & $1836^{+98}_{-80}$ \\[3pt]
    {\texttt{3376971401452460544}} & $0.5474 \pm 0.0272$ & $0.195 \pm 0.028$ & $-1.734 \pm 0.023$ & $14.6483 \pm 0.0028$ & $0.8012 \pm 0.0054$ & $1697^{+81}_{-82}$ \\[3pt]
    {\texttt{3376969923983750144}} & $0.4679 \pm 0.0273$ & $-0.062 \pm 0.027$ & $-2.664 \pm 0.020$ & $14.7047 \pm 0.0028$ & $0.8181 \pm 0.0054$ & $1967^{+122}_{-102}$ \\[3pt]
    {\texttt{3377067608719922176}} & $0.5076 \pm 0.0256$ & $0.244 \pm 0.030$ & $-1.727 \pm 0.024$ & $14.7173 \pm 0.0028$ & $0.9665 \pm 0.0052$ & $1830^{+116}_{-90}$ \\[3pt]
    {\texttt{3376925565561831936}} & $0.5040 \pm 0.0252$ & $0.438 \pm 0.033$ & $-1.653 \pm 0.025$ & $14.7437 \pm 0.0028$ & $1.1236 \pm 0.0054$ & $1846^{+102}_{-76}$ \\[3pt]
    {\texttt{3376924603489191936}} & $0.4635 \pm 0.0283$ & $0.213 \pm 0.032$ & $-1.731 \pm 0.025$ & $14.7465 \pm 0.0028$ & $1.2385 \pm 0.0065$ & $1991^{+116}_{-114}$ \\[3pt]
    {\texttt{3376925114587604992}} & $0.5114 \pm 0.0307$ & $0.148 \pm 0.040$ & $-1.800 \pm 0.029$ & $14.9029 \pm 0.0028$ & $0.9345 \pm 0.0074$ & $1805^{+96}_{-97}$ \\[3pt]
    {\texttt{3376972432244980224}} & $0.4819 \pm 0.0315$ & $0.350 \pm 0.039$ & $-1.841 \pm 0.030$ & $14.9769 \pm 0.0028$ & $1.0451 \pm 0.0059$ & $1898^{+132}_{-124}$ \\[3pt]
    {\texttt{3376924088093103104}} & $0.5807 \pm 0.0587$ & $0.192 \pm 0.064$ & $-1.263 \pm 0.049$ & $15.1543 \pm 0.0028$ & $1.2110 \pm 0.0052$ & $1654^{+157}_{-150}$ \\[3pt]
    {\texttt{3376922846844772864}} & $0.5675 \pm 0.0329$ & $0.259 \pm 0.035$ & $-1.935 \pm 0.027$ & $15.2152 \pm 0.0028$ & $1.0581 \pm 0.0100$ & $1662^{+92}_{-91}$ \\[3pt]
    {\texttt{3376976486693697024}} & $0.5228 \pm 0.0345$ & $0.181 \pm 0.040$ & $-1.748 \pm 0.031$ & $15.2969 \pm 0.0028$ & $1.0011 \pm 0.0069$ & $1771^{+112}_{-103}$ \\[3pt]
    {\texttt{3376922885502303232}} & $0.5269 \pm 0.0344$ & $0.280 \pm 0.038$ & $-1.939 \pm 0.030$ & $15.3330 \pm 0.0028$ & $1.0420 \pm 0.0059$ & $1781^{+113}_{-106}$ \\[3pt]
    {\texttt{3376916735109160960}} & $0.5428 \pm 0.0397$ & $0.344 \pm 0.040$ & $-1.741 \pm 0.028$ & $15.4024 \pm 0.0028$ & $1.3066 \pm 0.0063$ & $1702^{+91}_{-103}$ \\[3pt]
    {\texttt{3376921889069887488}} & $0.5523 \pm 0.0452$ & $0.352 \pm 0.045$ & $-1.956 \pm 0.035$ & $15.4827 \pm 0.0028$ & $1.1706 \pm 0.0060$ & $1699^{+133}_{-107}$ \\[3pt]
    {\texttt{3377019500790688256}} & $0.5483 \pm 0.0395$ & $0.325 \pm 0.055$ & $-1.814 \pm 0.040$ & $15.5810 \pm 0.0028$ & $1.1710 \pm 0.0060$ & $1705^{+108}_{-103}$ \\[3pt]
    {\texttt{3376972432244557824}} & $0.5384 \pm 0.0402$ & $0.210 \pm 0.047$ & $-1.824 \pm 0.039$ & $15.5968 \pm 0.0028$ & $1.1693 \pm 0.0066$ & $1730^{+129}_{-121}$ \\[3pt]
    {\texttt{3376976486689993728}} & $0.4837 \pm 0.0450$ & $0.232 \pm 0.050$ & $-2.041 \pm 0.039$ & $15.6137 \pm 0.0028$ & $1.2155 \pm 0.0082$ & $1927^{+221}_{-157}$ \\[3pt]
    {\texttt{3376923607056776704}} & $0.5028 \pm 0.0532$ & $0.192 \pm 0.059$ & $-1.872 \pm 0.046$ & $15.7072 \pm 0.0028$ & $1.5481 \pm 0.0074$ & $1833^{+166}_{-122}$ \\[3pt]
    {\texttt{3376925256324197376}} & $0.5470 \pm 0.0433$ & $0.222 \pm 0.055$ & $-1.776 \pm 0.041$ & $15.8269 \pm 0.0028$ & $1.3054 \pm 0.0071$ & $1722^{+168}_{-123}$ \\[3pt]
    {\texttt{3376921167515325952}} & $0.5719 \pm 0.0459$ & $0.373 \pm 0.059$ & $-1.800 \pm 0.044$ & $15.8409 \pm 0.0032$ & $1.3188 \pm 0.0115$ & $1614^{+113}_{-110}$ \\[3pt]
    {\texttt{3376923572697043456}} & $0.5716 \pm 0.0505$ & $0.221 \pm 0.052$ & $-2.222 \pm 0.042$ & $15.8611 \pm 0.0028$ & $1.3109 \pm 0.0079$ & $1659^{+161}_{-143}$ \\[3pt]
    {\texttt{3376970611178468864}} & $0.5596 \pm 0.0716$ & $0.048 \pm 0.067$ & $-1.826 \pm 0.054$ & $16.1328 \pm 0.0029$ & $1.5646 \pm 0.0083$ & $1712^{+240}_{-178}$ \\[3pt]
    {\texttt{3376921923429618688}} & $0.5620 \pm 0.0679$ & $0.369 \pm 0.058$ & $-1.916 \pm 0.049$ & $16.1609 \pm 0.0028$ & $1.5895 \pm 0.0101$ & $1659^{+264}_{-155}$ \\[3pt]
    {\texttt{3377020050543705088}} & $0.5784 \pm 0.0494$ & $0.673 \pm 0.066$ & $-2.459 \pm 0.050$ & $16.2055 \pm 0.0035$ & $1.7898 \pm 0.0154$ & $1645^{+126}_{-132}$ \\[3pt]
    {\texttt{3376973840993841152}} & $0.5951 \pm 0.0566$ & $0.111 \pm 0.063$ & $-1.702 \pm 0.049$ & $16.2470 \pm 0.0028$ & $1.6028 \pm 0.0076$ & $1645^{+175}_{-148}$ \\[3pt]
    {\texttt{3376972329165361152}} & $0.5621 \pm 0.0672$ & $0.418 \pm 0.069$ & $-1.676 \pm 0.053$ & $16.2643 \pm 0.0029$ & $1.4205 \pm 0.0099$ & $1698^{+179}_{-188}$ \\[3pt]
    {\texttt{3377019161489178624}} & $0.5409 \pm 0.0550$ & $0.788 \pm 0.074$ & $-2.451 \pm 0.056$ & $16.4378 \pm 0.0029$ & $1.4784 \pm 0.0187$ & $1768^{+264}_{-154}$ \\[3pt]
    {\texttt{3376922541904922624}} & $0.5720 \pm 0.0630$ & $-0.115 \pm 0.064$ & $-2.029 \pm 0.048$ & $16.4402 \pm 0.0029$ & $1.5736 \pm 0.0091$ & $1654^{+214}_{-144}$ \\[3pt]
    {\texttt{3376921884772003840}} & $0.4745 \pm 0.0695$ & $0.050 \pm 0.071$ & $-2.372 \pm 0.055$ & $16.4612 \pm 0.0029$ & $1.7503 \pm 0.0114$ & $1998^{+319}_{-249}$ \\[3pt]
    {\texttt{3376973463036723712}} & $0.4911 \pm 0.0672$ & $-0.174 \pm 0.076$ & $-2.709 \pm 0.060$ & $16.6194 \pm 0.0029$ & $1.4066 \pm 0.0096$ & $1931^{+309}_{-216}$ \\[3pt]
    {\texttt{3377019328991995904}} & $0.4852 \pm 0.0623$ & $0.368 \pm 0.086$ & $-2.236 \pm 0.069$ & $16.6273 \pm 0.0034$ & $1.6927 \pm 0.0214$ & $1989^{+229}_{-242}$ \\[3pt]
    {\texttt{3376973080782469120}} & $0.5657 \pm 0.0963$ & $0.369 \pm 0.089$ & $-1.809 \pm 0.074$ & $16.7622 \pm 0.0029$ & $1.5814 \pm 0.0126$ & $1785^{+477}_{-288}$ \\[3pt]
    {\texttt{3376925221964461568}} & $0.5002 \pm 0.0704$ & $0.936 \pm 0.095$ & $-2.067 \pm 0.073$ & $16.9230 \pm 0.0029$ & $1.5023 \pm 0.0145$ & $1927^{+272}_{-214}$ \\[3pt]
    {\texttt{3376924186874646528}} & $0.5579 \pm 0.0785$ & $0.496 \pm 0.092$ & $-2.098 \pm 0.071$ & $16.9391 \pm 0.0038$ & $1.7172 \pm 0.0236$ & $1806^{+285}_{-259}$ \\[3pt]
    {\texttt{3376920102363443200}} & $0.5398 \pm 0.0827$ & $0.474 \pm 0.107$ & $-1.586 \pm 0.084$ & $17.0398 \pm 0.0029$ & $1.6928 \pm 0.0171$ & $1816^{+270}_{-223}$ \\[3pt]
    {\texttt{3376973737914610688}} & $0.5001 \pm 0.0855$ & $0.334 \pm 0.094$ & $-2.306 \pm 0.076$ & $17.0640 \pm 0.0029$ & $1.6344 \pm 0.0163$ & $1914^{+350}_{-274}$ \\[3pt]
    {\texttt{3376922301386735104}} & $0.5294 \pm 0.0914$ & $0.595 \pm 0.100$ & $-1.944 \pm 0.077$ & $17.1922 \pm 0.0029$ & $1.7544 \pm 0.0171$ & $1949^{+528}_{-307}$ \\[3pt]
    {\texttt{3377019294632257024}} & $0.6352 \pm 0.1108$ & $0.270 \pm 0.154$ & $-1.821 \pm 0.116$ & $17.3191 \pm 0.0033$ & $2.0583 \pm 0.0261$ & $1634^{+271}_{-252}$ \\[3pt]
    {\texttt{3376976825994034176}} & $0.5292 \pm 0.0932$ & $-0.086 \pm 0.111$ & $-1.813 \pm 0.085$ & $17.3258 \pm 0.0030$ & $1.5655 \pm 0.0189$ & $1916^{+444}_{-270}$ \\[3pt]
    {\texttt{3377019367647589376}} & $0.5954 \pm 0.0892$ & $0.154 \pm 0.122$ & $-2.905 \pm 0.095$ & $17.3503 \pm 0.0031$ & $2.1368 \pm 0.0268$ & $1731^{+281}_{-253}$ \\[3pt]
    {\texttt{3376923602759009792}} & $0.6042 \pm 0.1132$ & $0.482 \pm 0.133$ & $-2.037 \pm 0.100$ & $17.4540 \pm 0.0035$ & $2.0503 \pm 0.0332$ & $1926^{+572}_{-432}$ \\[3pt]
    {\texttt{3376920613461764096}} & $0.5976 \pm 0.1043$ & $0.316 \pm 0.126$ & $-1.902 \pm 0.099$ & $17.4636 \pm 0.0033$ & $1.8939 \pm 0.0340$ & $1648^{+347}_{-257}$ \\[3pt]
    {\texttt{3376921408033559552}} & $0.6177 \pm 0.1232$ & $0.778 \pm 0.119$ & $-1.179 \pm 0.091$ & $17.4638 \pm 0.0030$ & $1.9646 \pm 0.0298$ & $1768^{+384}_{-324}$ \\[3pt]
    {\texttt{3377019191553039360}} & $0.5696 \pm 0.1415$ & $0.272 \pm 0.181$ & $-1.611 \pm 0.150$ & $17.8639 \pm 0.0040$ & $1.9981 \pm 0.0408$ & $1831^{+542}_{-358}$ \\[3pt]
\end{longtable}

\section{Stellar group members within 6 arcmin of explosion center}
\setlength{\LTcapwidth}{\linewidth}
\small
\setlength{\tabcolsep}{7pt}
\begin{longtable}{@{}l c c c c c c@{}}
\caption{\label{tab:app_explosion_group_members}The 20 likely member stars selected for the stellar group around the explosion center. The stars are ordered by increasing $G$ magnitude (i.e. from brightest to faintest). Parallaxes, proper motions and photometry are from \citet{2016A&A...595A...1G,2023A&A...674A...1G} and geometric distance from \citet{2021AJ....161..147B}.}\\
\toprule
Gaia DR3 \texttt{source\_id} & $\varpi$ & $\mu_{\alpha}^{*}$ & $\mu_{\delta}$ & $G$ & $G_{\rm BP}-G_{\rm RP}$ & $r_{\rm geo}$ \\
 & (mas) & (mas\,yr$^{-1}$) & (mas\,yr$^{-1}$) & (mag) & (mag) & (pc) \\
\midrule
\endfirsthead
\caption{Continued.}\\
\toprule
Gaia DR3 \texttt{source\_id} & $\varpi$ & $\mu_{\alpha}^{*}$ & $\mu_{\delta}$ & $G$ & $G_{\rm BP}-G_{\rm RP}$ & $r_{\rm geo}$ \\
 & (mas) & (mas\,yr$^{-1}$) & (mas\,yr$^{-1}$) & (mag) & (mag) & (pc) \\
\midrule
\endhead
\bottomrule
\endfoot
\bottomrule
\endlastfoot
    {\texttt{3377012731919116288}} & $0.5998 \pm 0.0234$ & $0.483 \pm 0.029$ & $-1.813 \pm 0.021$ & $10.1675 \pm 0.0029$ & $0.9084 \pm 0.0245$ & $1579^{+64}_{-54}$ \\[3pt]
    {\texttt{3377012663199640064}} & $0.5559 \pm 0.0170$ & $0.668 \pm 0.019$ & $-2.577 \pm 0.015$ & $12.1753 \pm 0.0028$ & $0.7399 \pm 0.0048$ & $1712^{+76}_{-48}$ \\[3pt]
    {\texttt{3377012697559377920}} & $0.5553 \pm 0.0139$ & $0.376 \pm 0.016$ & $-2.221 \pm 0.012$ & $12.5143 \pm 0.0028$ & $0.7503 \pm 0.0049$ & $1704^{+42}_{-37}$ \\[3pt]
    {\texttt{3377011911584237568}} & $0.5403 \pm 0.0152$ & $0.436 \pm 0.017$ & $-1.564 \pm 0.014$ & $13.2397 \pm 0.0028$ & $0.8200 \pm 0.0049$ & $1716^{+48}_{-43}$ \\[3pt]
    {\texttt{3377036100840001536}} & $0.5399 \pm 0.0203$ & $0.261 \pm 0.017$ & $-2.452 \pm 0.015$ & $13.2622 \pm 0.0028$ & $0.7838 \pm 0.0049$ & $1725^{+61}_{-62}$ \\[3pt]
    {\texttt{3377036100840002048}} & $0.5402 \pm 0.0209$ & $0.289 \pm 0.018$ & $-2.276 \pm 0.015$ & $13.8365 \pm 0.0028$ & $0.8063 \pm 0.0057$ & $1717^{+67}_{-57}$ \\[3pt]
    {\texttt{3377013182894545408}} & $0.5269 \pm 0.0179$ & $0.351 \pm 0.020$ & $-1.714 \pm 0.015$ & $13.8919 \pm 0.0028$ & $0.8037 \pm 0.0050$ & $1767^{+59}_{-61}$ \\[3pt]
    {\texttt{3377031599714287104}} & $0.5015 \pm 0.0241$ & $0.400 \pm 0.023$ & $-1.708 \pm 0.019$ & $14.4694 \pm 0.0028$ & $1.4360 \pm 0.0052$ & $1847^{+89}_{-71}$ \\[3pt]
    {\texttt{3377013316036365312}} & $0.5468 \pm 0.0303$ & $0.352 \pm 0.029$ & $-1.710 \pm 0.024$ & $14.6345 \pm 0.0028$ & $0.8995 \pm 0.0056$ & $1702^{+70}_{-65}$ \\[3pt]
    {\texttt{3377012701858219520}} & $0.5713 \pm 0.0265$ & $0.416 \pm 0.031$ & $-1.759 \pm 0.023$ & $14.9104 \pm 0.0028$ & $0.9518 \pm 0.0050$ & $1637^{+92}_{-70}$ \\[3pt]
    {\texttt{3377013148534813184}} & $0.5503 \pm 0.0292$ & $0.496 \pm 0.033$ & $-2.280 \pm 0.025$ & $15.1610 \pm 0.0028$ & $1.0420 \pm 0.0052$ & $1699^{+85}_{-68}$ \\[3pt]
    {\texttt{3377011877224494592}} & $0.5326 \pm 0.0328$ & $0.540 \pm 0.035$ & $-1.534 \pm 0.027$ & $15.3833 \pm 0.0028$ & $1.3549 \pm 0.0060$ & $1730^{+111}_{-87}$ \\[3pt]
    {\texttt{3377013178596141056}} & $0.5036 \pm 0.0443$ & $0.361 \pm 0.042$ & $-1.713 \pm 0.033$ & $15.5660 \pm 0.0028$ & $1.3786 \pm 0.0062$ & $1827^{+160}_{-145}$ \\[3pt]
    {\texttt{3377008200732505600}} & $0.5254 \pm 0.0472$ & $0.442 \pm 0.053$ & $-1.702 \pm 0.040$ & $15.8869 \pm 0.0028$ & $1.5224 \pm 0.0089$ & $1805^{+160}_{-169}$ \\[3pt]
    {\texttt{3377007891495041536}} & $0.5398 \pm 0.0492$ & $0.294 \pm 0.051$ & $-2.607 \pm 0.039$ & $16.0851 \pm 0.0028$ & $1.3686 \pm 0.0075$ & $1794^{+197}_{-157}$ \\[3pt]
    {\texttt{3377011739785552896}} & $0.5352 \pm 0.0511$ & $0.407 \pm 0.051$ & $-1.737 \pm 0.040$ & $16.2217 \pm 0.0028$ & $2.0390 \pm 0.0103$ & $1805^{+167}_{-154}$ \\[3pt]
    {\texttt{3377036062191097344}} & $0.5979 \pm 0.0572$ & $0.388 \pm 0.053$ & $-1.623 \pm 0.044$ & $16.3158 \pm 0.0030$ & $1.6619 \pm 0.0102$ & $1606^{+157}_{-126}$ \\[3pt]
    {\texttt{3377036135199739904}} & $0.6109 \pm 0.0791$ & $0.289 \pm 0.066$ & $-2.387 \pm 0.056$ & $16.4115 \pm 0.0031$ & $1.5484 \pm 0.0158$ & $1581^{+198}_{-161}$ \\[3pt]
    {\texttt{3377007650976873472}} & $0.5332 \pm 0.0533$ & $0.358 \pm 0.061$ & $-1.772 \pm 0.046$ & $16.4140 \pm 0.0029$ & $1.6630 \pm 0.0103$ & $1768^{+214}_{-135}$ \\[3pt]
    {\texttt{3377008540031296512}} & $0.5890 \pm 0.0884$ & $0.584 \pm 0.096$ & $-2.383 \pm 0.073$ & $17.0665 \pm 0.0031$ & $1.9714 \pm 0.0137$ & $1734^{+334}_{-268}$ \\[3pt]
\end{longtable}

\end{document}